\newif\ifuserevtex
\IfFileExists{revtex4-2.cls}{%
  \userevtextrue
  \documentclass[pre,twocolumn,floatfix,superscriptaddress]{revtex4-2}
}{%
  \userevtexfalse
  \documentclass[twocolumn]{article}
}
\usepackage{graphicx,amsfonts,amssymb,amsmath,hyperref,xcolor}
\usepackage{tikz}
\usetikzlibrary{arrows.meta}
\usepackage[utf8]{inputenc}

\hypersetup{hidelinks,
 pdftitle={A nonperturbative renormalization-group approach to crystalline membranes under stress},
 pdfauthor={O. Coquand and D. Mouhanna}}

\begin{document}

\title{A nonperturbative renormalization-group approach to crystalline membranes under stress}

\ifuserevtex
\author{O. Coquand}
\email{olivier.coquand@univ-perp.fr}
\affiliation{Laboratoire de Mod\'elisation Pluridisciplinaire et Simulations,
Universit\'e de Perpignan Via Domitia, 52 avenue Paul Alduy, F-66860 Perpignan, France}

\author{D. Mouhanna}
\email{mouhanna@lptmc.jussieu.fr}
\affiliation{Sorbonne Universit\'e, CNRS, Laboratoire de Physique Th\'eorique de la Mati\`ere Condens\'ee,
LPTMC, F-75005 Paris, France}
\else
\author{%
O. Coquand$^{1}$ \and D. Mouhanna$^{2}$\\[1mm]
\small $^1$Laboratoire de Mod\'elisation Pluridisciplinaire et Simulations,
Universit\'e de Perpignan Via Domitia, F-66860 Perpignan, France\\
\small $^2$Sorbonne Universit\'e, CNRS, Laboratoire de Physique Th\'eorique de la Mati\`ere Condens\'ee,
LPTMC, F-75005 Paris, France\\
\small \texttt{olivier.coquand@univ-perp.fr}, \texttt{mouhanna@lptmc.jussieu.fr}
}
\fi


\begin{abstract}
We present a nonperturbative renormalization-group (NPRG) description of the response of thermally fluctuating crystalline membranes to isotropic mechanical constraints in the plane of the membrane, with particular emphasis on buckling. We analyze the fixed-stress (isotensional) and fixed-extension (isometric) ensembles, related by a Legendre transformation. We use the NPRG flow of the effective action to determine the scale dependence of the spontaneous extension and elastic couplings, and to describe the membrane response under imposed stress or imposed extension. We derive the stress- and strain-controlled characteristic-length exponents, their relation $\nu_e=\theta\nu_\sigma$, and the finite-size scaling of the buckling threshold. Here $\theta=(2-\eta)/(D-2+\eta)$ is the anomalous stress--strain exponent, expressed in terms of the flat-phase bending exponent $\eta$; the strain-controlled scaling assumes a coupling to the relevant mechanical scaling field. We compare our results with the perturbative analysis of Guitter \emph{et al.} and with Shankar and Nelson's treatment, which identifies an additional constrained fixed point after integrating out the homogeneous in-plane deformation. In the homogeneous NPRG description, the two characteristic-length exponents are obtained from the flat-phase fixed point through the anomalous stress--strain relation. This offers an alternative interpretation of the distinct universality classes recently reported by Granato \emph{et al.}\@ Finally, we examine the strong-tension crossover, where flexural fluctuations are suppressed and conventional elastic behavior is progressively recovered.
\end{abstract}

\maketitle

\section{Introduction}

Crystalline membranes provide one of the clearest examples of how geometry, elasticity, and fluctuations combine to produce unconventional long-distance physics; classic overviews of the subject can be found in Refs.~\cite{bowick01,nelson04book}. In the flat phase, thermal fluctuations strongly renormalize the elastic response: the bending rigidity becomes scale dependent and increases with observation scale, while the in-plane elastic moduli are softened. This anomalous elasticity was established in the continuum and renormalization-group descriptions of crystalline membranes~\cite{nelson87,aronovitz88,aronovitz89,guitter89}. Early studies of crumpling and flat-phase elasticity were developed using complementary theoretical approaches~\cite{paczuski88,davidguitter88,guitter88,ledoussal92}. Quantitative descriptions of the flat phase have subsequently been developed within, among other methods, the self-consistent screening approximation~\cite{gazit09,ledoussal18}, the nonperturbative renormalization group (NPRG)~\cite{kownacki09}, and $\varepsilon$-expansion approaches~\cite{mauri20,coquand20a,metayer22,pikelner22,metayer24,metayerteber25}. This anomalous flat-phase physics is central to the description of free-standing two-dimensional materials such as graphene, where rippling and the scale dependence of the elastic coefficients have also been observed or reproduced in atomistic studies~\cite{meyer07,fasolino07,los09,los16}.

A natural extension of this problem is to understand how a membrane in the flat phase responds to external mechanical constraints. Tensile stress tends to stretch the membrane and suppress long-wavelength flexural fluctuations, whereas sufficiently strong compression destabilizes the flat configuration and drives the system toward buckling. At zero temperature, buckling is a familiar long-wavelength instability: when a thin elastic object is sufficiently compressed, the flat configuration ceases to minimize the elastic energy and the system develops an out-of-plane deformation. For ordinary plates and shells, this phenomenon is usually described within classical elasticity theory, and the distinction between force-controlled and displacement-controlled protocols is conceptually straightforward.

For thermally fluctuating crystalline membranes, however, the situation is considerably subtler. The flat phase itself is governed by a nontrivial infrared fixed point, and the bending rigidity and in-plane elastic moduli are already scale dependent before buckling sets in. Consequently, the relation between stress, strain, and mechanical instability cannot be understood solely in terms of bare elastic constants. Buckling is naturally viewed as a mechanical perturbation of this anomalous flat-phase fixed point. Early renormalization-group studies of stressed or constrained polymerized membranes already uncovered nontrivial scaling relations between stress, strain, and the long-wavelength flexural response~\cite{aronovitz89,guitter89}, while more recent analytical and numerical work has revealed further fluctuation-induced effects on thermalized buckling thresholds and critical scaling~\cite{morshedifard21,shankar21,granato25,granato26}. These results motivate a renormalization-group formulation in which the spontaneous extension, the imposed mechanical variable, and the associated stress response remain simultaneously explicit.

A distinct buckling problem arises when an external orientational field explicitly breaks rotational invariance in embedding space. Le Doussal and Radzihovsky showed that such a perturbation can destabilize the isotropic flat-phase fixed point and lead to different critical behavior~\cite{ledoussal21field}.

The isotropic in-plane mechanical constraint also produces an important crossover on the tensile side. At sufficiently large positive tension, long-wavelength flexural fluctuations are strongly screened: the quadratic-gradient contribution eventually dominates over the bending $q^4$ term in the flexural propagator. The resulting cutoff of anomalous elasticity under strain or tension has been analyzed theoretically and numerically and is directly relevant to the nonlinear mechanical response of suspended graphene~\cite{los16,gornyi17,lopez17,nicholl17,burmistrov18b}. In this tension-dominated regime, the anomalous elasticity characteristic of the tensionless flat phase is progressively suppressed. We return to this regime in Sec.~\ref{SecOS}.

A second source of subtlety is the role of thermodynamic ensembles. One may either prescribe the projected extension of the membrane and measure the induced stress, or prescribe an external stress and allow the extension to adjust. These define the isometric and isotensional ensembles, respectively. The conjugate mechanical variables are the isotropic stress $\sigma$ and the homogeneous isotropic strain $e$, and we denote the corresponding equilibrium free-energy densities by $F_e(e)$ and $F_\sigma(\sigma)$. The first is the fixed-extension, Helmholtz-type member of the pair, while the second is the fixed-stress, Gibbs-type member. They are related by a Legendre transformation. At the mean-field level this distinction is particularly transparent: an imposed stress shifts the equilibrium extension of the flat membrane, whereas an imposed extension generates the corresponding conjugate stress.

Once fluctuations are included, however, the implementation of this thermodynamic relation depends strongly on the variables used to formulate the field theory. In standard perturbative treatments, the membrane configuration is decomposed into in-plane phonon modes and out-of-plane flexural modes around a chosen flat background. After this decomposition, the extension parameter generally disappears as an explicit coupling of the action. The relation between stress and a displacement of the flat reference configuration must then be reconstructed indirectly, typically through field redefinitions and Ward identities.

We formulate buckling within the NPRG directly in terms of the membrane embedding field. This preserves rotational invariance in the effective-action ansatz and keeps the spontaneous flat extension explicit alongside the running elastic moduli and field renormalization. The homogeneous volume--tension reparametrization then relates a shift of the preferred extension to isotropic stress; here ``volume'' refers to the projected $D$-dimensional volume (area when $D=2$).

The isometric and isotensional ensembles share this homogeneous effective-action structure and differ in their external control variable. Imposed stress selects the equilibrium extension in the isotensional ensemble; imposed extension generates the internal reaction stress in the isometric ensemble. Their singular equation of state connects the characteristic scales while allowing regular contributions to the fixed-extension response. This also facilitates comparison with the perturbative two-field construction and the reduced flexural treatments~\cite{aronovitz89,guitter89,shankar21}.

Our aims are to distinguish spontaneous, imposed, and stress-selected extensions and their Legendre-dual free energies; derive the corresponding NPRG homogeneous projections and buckling scaling laws; compare the two ensembles with earlier perturbative approaches; and characterize the tension-dominated crossover of the flat-phase elastic response.

The article is organized as follows. Section~II introduces the elastic model, the two mechanical ensembles, and their thermodynamic relation. Section~III develops the NPRG formulation, studies the constrained response and finite-size scaling, and compares the results with perturbative approaches. Section~IV examines the tension-dominated regime. Section~V concludes; technical derivations are collected in the appendices.

\section{Polymerized membranes in their flat phase: thermodynamic potentials, stress and strain}

\subsection{Free membrane and spontaneous flat state}

We consider a $D$-dimensional crystalline membrane embedded in a $d$-dimensional Euclidean space. A material point of the membrane is labeled by the internal-coordinate vector
\begin{equation}
\mathbf{x}=(x^1,\ldots,x^D)\in\mathbb{R}^D,
\label{eqInternalCoordinates}
\end{equation}
and its position in embedding space is specified by the map
\begin{equation}
\mathbf{x}\longmapsto \mathbf{R}(\mathbf{x})\in\mathbb{R}^d.
\label{eqEmbeddingMap}
\end{equation}

At long distances, the intrinsic elastic free-energy functional of an unconstrained isotropic polymerized membrane in its flat phase can be written as
\begin{equation}
\mathcal F_0[\mathbf R]
=
\int d^D x
\left[
\frac{\kappa}{2}\big(\partial_\alpha^2\mathbf R\big)^2
+
\frac{1}{2}\,
c_{\alpha\beta\gamma\delta}\,
u_{\alpha\beta}u_{\gamma\delta}
\right],
\label{action1}
\end{equation}
where $\kappa$ is the bending rigidity and $u_{\alpha\beta}$ is the nonlinear strain tensor relative to the spontaneous flat state, defined explicitly in Eq.~(\ref{strain}) below. The isotropic elasticity tensor is
\begin{equation}
c_{\alpha\beta\gamma\delta}
=
\lambda\,\delta_{\alpha\beta}\delta_{\gamma\delta}
+
\mu\left(
\delta_{\alpha\gamma}\delta_{\beta\delta}
+
\delta_{\alpha\delta}\delta_{\beta\gamma}
\right).
\label{eqElasticTensor}
\end{equation}
Greek indices $\alpha,\beta,\gamma,\delta=1,\ldots,D$ label internal membrane coordinates and are summed over when repeated, while $\lambda$ and $\mu$ are the Lam\'e coefficients. Mechanical stability requires
\begin{equation}
\kappa>0,\qquad
\mu>0,\qquad
K\equiv\lambda+\frac{2\mu}{D}>0,
\label{eqStability}
\end{equation}
where $K$ is the bulk modulus associated with an isotropic dilation. For $D=2$, $K=\lambda+\mu$. All quantities in this section are expressed in physical units.

A generic spatially uniform flat configuration is parametrized as
\begin{equation}
\mathbf R_0(\mathbf x;\zeta)
\equiv
\langle\mathbf R(\mathbf x)\rangle
=
\zeta\,x^\alpha\mathbf e_\alpha,
\label{eqGenericFlatConfiguration}
\end{equation}
where $\{\mathbf e_\alpha\}_{1\leq\alpha\leq D}$ is an orthonormal basis of the average tangent plane. The parameter $\zeta$ is the linear projected extension. We denote its square by
\begin{equation}
\rho\equiv\zeta^2.
\label{eqRhoDefinitions}
\end{equation}

For a free membrane, the ground state is flat, and its equilibrium configuration is
\begin{equation}
\mathbf R_{\rm sp}(\mathbf x)
=
\zeta_{\rm sp}\,x^\alpha\mathbf e_\alpha.
\label{minimum}
\end{equation}
Here $\zeta_{\rm sp}$ is the spontaneous linear extension, and $\rho_{\rm sp}$ denotes the corresponding value of $\rho$.

The strain tensor is defined relative to this spontaneous flat state,
\begin{equation}
u_{\alpha\beta}[\mathbf R]
=
\frac12\left(
\partial_\alpha\mathbf R\cdot\partial_\beta\mathbf R
-
\rho_{\rm sp}\delta_{\alpha\beta}
\right).
\label{strain}
\end{equation}
For the uniform flat state Eq.~(\ref{eqGenericFlatConfiguration}),
\begin{equation}
u_{\alpha\beta}(\rho)
=
\frac12\left(\rho-\rho_{\rm sp}\right)\delta_{\alpha\beta},
\qquad
u_{\alpha\alpha}(\rho)
=
\frac{D}{2}\left(\rho-\rho_{\rm sp}\right).
\label{eqUniformStrain}
\end{equation}
The corresponding free-energy density is
\begin{equation}
U_0(\rho)
=
\frac{D^2}{8}K
\left(\rho-\rho_{\rm sp}\right)^2.
\label{eqUMF}
\end{equation}

At the mean-field level, we distinguish three projected extensions:
\begin{enumerate}
\item $\zeta_{\rm sp}$ (or $\rho_{\rm sp}$) is the spontaneous extension of the free membrane;
\item $\zeta_{\rm ext}$ (or $\rho_{\rm ext}$) is the projected extension externally imposed in the isometric ensemble;
\item $\zeta_{\rm eq}$ (or $\rho_{\rm eq}$) is the equilibrium extension selected in response to a prescribed stress in the isotensional ensemble.
\end{enumerate}
All quantities in this section are mean-field, scale-independent variables.

\subsection{Isotropic stress and conjugate deformation}

The two mechanical ensembles are most naturally formulated in terms of the conjugate pair formed by an isotropic homogeneous strain and an isotropic stress. At the level of the homogeneous flat sector, a stress tensor $\sigma_{\alpha\beta}$ couples linearly to the strain,
\begin{equation}
\Delta U
=
-\sigma_{\alpha\beta}\,u_{\alpha\beta}.
\label{eqStressStrainCoupling}
\end{equation}
For isotropic stress,
\begin{equation}
\sigma_{\alpha\beta}
=
\sigma\,\delta_{\alpha\beta},
\label{eqIsotropicStressTensor}
\end{equation}
only the trace $u_{\alpha\alpha}$ enters. We adopt the thermodynamic convention that $\sigma>0$ denotes tension.

The scalar homogeneous strain is therefore
\begin{equation}
e(\rho)
\equiv
u_{\alpha\alpha}(\rho)
=
\frac{D}{2}\left(\rho-\rho_{\rm sp}\right),
\label{eqScalarStrain}
\end{equation}
whose conjugate generalized force is the isotropic stress.

\subsubsection{Isotensional ensemble}

In the isotensional ensemble, the external stress $\sigma^{\rm ext}$ is fixed by the environment, while $\rho$ is allowed to adjust. To make the mechanical implementation of the two ensembles as parallel as possible, it is useful to introduce the auxiliary stress-controlled variational functional
\begin{equation}
\boxed{
\mathcal L_\sigma(\rho;\sigma^{\rm ext})
\equiv
U_0(\rho)
-
\frac{D}{2}\sigma^{\rm ext}
\left(\rho-\rho_{\rm sp}\right)
}
\label{eqStressControlledMF}
\end{equation}
or, equivalently, $\mathcal L_\sigma=U_0-\sigma^{\rm ext}e$. The equilibrium extension $\rho_{\rm eq}$ is determined by the stationarity condition
\begin{equation}
\left.
\frac{\partial\mathcal L_\sigma}{\partial\rho}
\right|_{\rho=\rho_{\rm eq}}
=0.
\label{eqIsoTStationarityMF}
\end{equation}
Using Eq.~(\ref{eqUMF}), this condition gives
\begin{equation}
\sigma^{\rm ext}
=
\frac{2}{D}
\left.
\frac{\partial U_0}{\partial\rho}
\right|_{\rho=\rho_{\rm eq}}
=
\frac{D}{2}K
\left(
\rho_{\rm eq}-\rho_{\rm sp}
\right).
\label{eqEOSisoT_MF}
\end{equation}
Thus $\sigma^{\rm ext}>0$ corresponds to tension, whereas $\sigma^{\rm ext}<0$ corresponds to compression.

\subsubsection{Isometric ensemble}

In the isometric ensemble, $\rho_{\rm ext}$ denotes the homogeneous squared projected extension prescribed by the boundary geometry. For an isotropically clamped frame this means that its projected linear scale is $\zeta_{\rm ext}=\sqrt{\rho_{\rm ext}}$ (and, for $D=2$, its projected area is $A_{\rm proj}=\rho_{\rm ext}V_2$, where $V_2$ is the internal area of the membrane). The prescribed frame displacement fixes the projected extension while allowing the local metric $\partial_\alpha\mathbf R\cdot\partial_\beta\mathbf R$ to fluctuate. The internal stress is the corresponding mechanical response. The homogeneous constraint can be implemented by introducing the auxiliary Lagrange functional
\begin{equation}
\boxed{
\mathcal L_e
(\rho,\sigma^{\rm int};\rho_{\rm ext})
\equiv
U_0(\rho)
-
\frac{D}{2}\sigma^{\rm int}
\left(\rho-\rho_{\rm ext}\right)
},
\label{eqIsometricLagrangeMF}
\end{equation}
where $\sigma^{\rm int}$ plays the role of the Lagrange multiplier conjugate to the imposed extension. The two stationarity conditions are
\begin{equation}
\frac{\partial\mathcal L_e}
{\partial\sigma^{\rm int}}
=0,
\qquad
\frac{\partial\mathcal L_e}
{\partial\rho}
=0.
\label{eqIsoMStationarityMF}
\end{equation}
The first condition imposes the constraint itself,
\begin{equation}
\rho=\rho_{\rm ext},
\label{eqIsoMConstraintMF}
\end{equation}
whereas the second gives
\begin{equation}
\frac{\partial U_0}{\partial\rho}
=
\frac{D}{2}\sigma^{\rm int}.
\end{equation}
Combining the two relations yields
\begin{equation}
\sigma^{\rm int}
=
\frac{2}{D}
\left.
\frac{\partial U_0}{\partial\rho}
\right|_{\rho=\rho_{\rm ext}}
=
\frac{D}{2}K
\left(
\rho_{\rm ext}-\rho_{\rm sp}
\right).
\label{eqEOSisoM_MF}
\end{equation}
Hence a frame that stretches the membrane, $\rho_{\rm ext}>\rho_{\rm sp}$, produces a positive tensile stress, whereas compression produces a negative stress.

\subsection{Thermodynamic potentials and Legendre duality}

The two variational problems defined by $\mathcal L_e$ in
Eq.~(\ref{eqIsometricLagrangeMF}) and $\mathcal L_\sigma$ in
Eq.~(\ref{eqStressControlledMF}) correspond to different mechanical
control variables. In the isometric ensemble, the projected extension
is prescribed and the internal stress is the response; in the
isotensional ensemble, the applied stress is prescribed and the
extension is the response. The equilibrium values of these
functionals define the thermodynamic potentials appropriate to each
protocol.

In what follows, we denote by $e$ the homogeneous isotropic strain
associated with the projected frame extension, defined in
Eq.~(\ref{eqScalarStrain}), by $F_e(e)$ the free-energy density at
fixed extension, and by $F_\sigma(\sigma)$ the equilibrium potential
at fixed stress. At constrained equilibrium, the Lagrange-multiplier term in Eq.~(\ref{eqIsometricLagrangeMF}) vanishes because $\rho=\rho_{\rm ext}$, and the fixed-extension free-energy density in the homogeneous mean-field description is
\begin{equation}
F_e(e)=U_0\bigl(\rho(e)\bigr),
\qquad
\rho(e)=\rho_{\rm sp}+\frac{2e}{D}.
\label{eqFeDefinition}
\end{equation}

For a prescribed stress $\sigma$, the equilibrium value of
$\mathcal L_\sigma$ is obtained by minimizing with respect to the
homogeneous extension. Since
$\mathcal L_\sigma(\rho;\sigma)=U_0(\rho)-\sigma e(\rho)$,
Eq.~(\ref{eqFeDefinition}) gives
\begin{equation}
\begin{aligned}
F_\sigma(\sigma)
&=\min_\rho\mathcal L_\sigma(\rho;\sigma)\\
&=\min_e\left[F_e(e)-\sigma e\right].
\end{aligned}
\label{eqLegendre1}
\end{equation}
Thus, fixing the stress selects an equilibrium point on the
fixed-extension free-energy curve. At a differentiable stable minimum
$e_{\rm eq}(\sigma)$, the slope of this curve equals the prescribed
stress. Differentiation of the minimized potential with respect to
$\sigma$ gives the equilibrium extension:
\begin{equation}
\begin{aligned}
\sigma
&=\sigma^{\rm int}\bigl(e_{\rm eq}(\sigma)\bigr)
=\left.\frac{dF_e}{de}\right|_{e=e_{\rm eq}(\sigma)},\\
e_{\rm eq}(\sigma)
&=-\frac{dF_\sigma}{d\sigma}.
\end{aligned}
\label{eqConjugacy}
\end{equation}
The first equality identifies the reaction stress obtained in the
isometric ensemble with the applied stress required to select the
same homogeneous state in the isotensional ensemble. The two
potentials therefore encode the same equilibrium equation of state,
expressed in conjugate mechanical variables.

For a convex $F_e(e)$, the inverse Legendre relation is
\begin{equation}
F_e(e)=\max_\sigma\left[F_\sigma(\sigma)+\sigma e\right].
\label{eqLegendre2}
\end{equation}
When the homogeneous mean-field potential is nonconvex, the inverse
transform gives its convex envelope and selects stable equilibrium
branches.

\subsection{Homogeneous volume--tension reparametrization in the flat phase}

The linear stress--extension relations obtained in
Eqs.~(\ref{eqEOSisoT_MF}) and (\ref{eqEOSisoM_MF}) show that a prescribed
isotropic stress selects a flat extension shifted from the spontaneous
one by an amount proportional to the stress. Since the homogeneous
potential $U_0(\rho)$ in Eq.~(\ref{eqUMF}) is quadratic, this shift
changes the position of its minimum but not its curvature, as shown
by the equivalent representation below, up to a field-independent
constant. We call this property a homogeneous volume--tension
reparametrization. It is specific to the quadratic homogeneous sector;
for a general potential containing higher powers of the homogeneous
strain, the stress source tilts the potential, and the resulting
minimum must be determined from its full form.

For the isotensional ensemble, the fixed-stress variational functional of Eq.~(\ref{eqStressControlledMF}) reads
\begin{equation}
\begin{aligned}
U_0(\rho)
&-\frac{D}{2}\sigma^{\rm ext}\left(\rho-\rho_{\rm sp}\right)
\\
&=
\frac{D^2}{8}K\left(\rho-\rho_{\rm sp}\right)^2
-
\frac{D}{2}\sigma^{\rm ext}\left(\rho-\rho_{\rm sp}\right).
\end{aligned}
\label{eqUsigmaRho}
\end{equation}
The fixed-stress potential can equivalently be written in terms of its shifted minimum as
\begin{equation}
\begin{aligned}
U_0(\rho)
&-\frac{D}{2}\sigma^{\rm ext}\left(\rho-\rho_{\rm sp}\right)
\\
&=
\frac{D^2}{8}K\left(\rho-\rho_{\rm eq}\right)^2
-
\frac{(\sigma^{\rm ext})^2}{2K},
\end{aligned}
\label{eqCompleteSquare}
\end{equation}
where
\begin{equation}
\rho_{\rm eq}
=
\rho_{\rm sp}
+
\frac{2\sigma^{\rm ext}}{DK}.
\label{eqShiftedExtension}
\end{equation}
The applied stress thus shifts the homogeneous minimum from $\rho_{\rm sp}$ to $\rho_{\rm eq}$ without changing the quadratic curvature. Evaluating Eq.~(\ref{eqCompleteSquare}) at this new minimum gives the fixed-stress free energy,
\begin{equation}
F_\sigma(\sigma^{\rm ext})
=
-\frac{(\sigma^{\rm ext})^2}{2K}.
\label{eqFsigmaQuadratic}
\end{equation}
For fixed extension, substituting $\rho-\rho_{\rm sp}=2e/D$ from Eq.~(\ref{eqScalarStrain}) into the homogeneous potential Eq.~(\ref{eqUMF}) instead gives
\begin{equation}
F_e(e)=\frac{K}{2}e^2.
\label{eqFeQuadratic}
\end{equation}
The two expressions satisfy the Legendre relations~(\ref{eqLegendre1}) and (\ref{eqConjugacy}): the minimizing strain is $e_*=\sigma/K$, and $F_e(e_*)-\sigma e_*=F_\sigma(\sigma)$.

The same relation appears in the opposite direction in the isometric ensemble. There the squared extension is imposed, $\rho=\rho_{\rm ext}$,
and the mismatch between the imposed configuration and the spontaneous
one generates the conjugate stress
\begin{equation}
\sigma^{\rm int}
=
\frac{D}{2}K
\left(
\rho_{\rm ext}-\rho_{\rm sp}
\right),
\label{eqVolumeTensionIsoM}
\end{equation}
as obtained in Eq.~(\ref{eqEOSisoM_MF}). Hence, within the flat phase,
changing the preferred extension by an isotropic amount and applying
the corresponding isotropic stress are two equivalent ways of
parametrizing the same homogeneous elastic mismatch.

Within the quadratic homogeneous flat sector, this equivalence expresses
the stress sector as a shift of the reference flat extension. It provides
a direct bridge between the NPRG formulation, in which the spontaneous
extension remains explicit, and perturbative formulations in which a
change of reference configuration is represented by a linear strain term.
The thermodynamic relation between the two ensembles is supplied, in
parallel, by the Legendre transformation of the previous subsection.
\subsection{Relation to the perturbative formulation of Guitter \emph{et al.}}

The comparison with the perturbative formulation of Guitter \emph{et al.} is useful because it makes explicit how the same mechanical mismatch can be represented either through the choice of reference configuration or through a term linear in the strain. In their construction, the membrane is expanded around an imposed flat configuration
\begin{equation}
\mathbf X_s(\mathbf x)
=
\zeta\,\mathbf X^0(\mathbf x),
\label{eqGuitterXs}
\end{equation}
where we denote the internal coordinate by $\mathbf x$ (rather than by the symbol used in Ref.~\cite{guitter89}, in order to reserve $\sigma$ for stress) and $\zeta$ is the imposed scale factor. This background is fixed by the boundary conditions and is not, in general, an extremum of the unconstrained effective Hamiltonian.

After rescaling the internal coordinates and decomposing fluctuations into in-plane and flexural components, their flat-phase Hamiltonian takes the schematic form
\begin{equation}
\begin{split}
\mathcal H_{\rm flat}
=
\int d^D x\,
\Big[
&\frac12(\partial^2\mathbf h)^2
+\tau_0 u_{\alpha\alpha}\\
&+\frac{\lambda_0}{2}u_{\alpha\alpha}^2
+\mu_0 u_{\alpha\beta}u_{\alpha\beta}
\Big].
\end{split}
\label{eqGuitterFlat}
\end{equation}
In this parametrization, the stress associated with the non-extremality of the imposed reference configuration is represented by the linear strain term $\tau_0 u_{\alpha\alpha}$. The coefficient $\tau_0$ vanishes when the chosen reference configuration is an extremum of the unconstrained Hamiltonian. Guitter \emph{et al.} thus encode the mechanical mismatch through a linear strain term tied to the chosen reference configuration, while the present formulation keeps the spontaneous and mechanically constrained extensions explicit.

The relation between two choices of flat reference can be made explicit. If
\begin{equation}
u_{\alpha\beta}^{(s)}
=
u_{\alpha\beta}^{(0)}
+
a\,\delta_{\alpha\beta},
\label{eqShiftStrain}
\end{equation}
then
\begin{align}
&
\tau\,u_{\alpha\alpha}^{(s)}
+
\frac{\lambda}{2}
\big(u_{\alpha\alpha}^{(s)}\big)^2
+
\mu\,
u_{\alpha\beta}^{(s)}u_{\alpha\beta}^{(s)}
\nonumber\\
&\qquad =
\tau'\,u_{\alpha\alpha}^{(0)}
+
\frac{\lambda}{2}
\big(u_{\alpha\alpha}^{(0)}\big)^2
+
\mu\,
u_{\alpha\beta}^{(0)}u_{\alpha\beta}^{(0)}
+\mathrm{const.},
\end{align}
where
\begin{equation}
\tau'
=
\tau+(D\lambda+2\mu)a
=
\tau+DK\,a.
\label{eqTensionRedef}
\end{equation}
Thus a shift of the flat reference background necessarily induces a redefinition of the coefficient of the linear strain term.

For free boundary conditions, the affine part of the phonon field can be shifted and the linear term can be absorbed into a redefinition of the reference extension. Under fixed-frame boundary conditions this affine deformation is constrained, and the residual linear term carries the mechanical response to the imposed frame. The NPRG formulation used below keeps the spontaneous flat minimum explicit at every scale and therefore provides a direct way of following the corresponding reference shift.

\section{NPRG approach to the flat phase}

The starting point is the intrinsic elastic energy of Eq.~(\ref{action1}), with the strain tensor defined in Eq.~(\ref{strain}). The spontaneous flat extension and the elastic moduli introduced in Sec.~II become scale-dependent quantities once fluctuations are included.

The purpose of the NPRG treatment is to determine how this elastic
description is modified as fluctuations are progressively integrated
out. This is particularly important for crystalline membranes because
the flat phase is itself governed by strong long-wavelength
fluctuations. The bending rigidity and the in-plane elastic moduli are
renormalized, and the position of the minimum characterizing the flat
state is renormalized as well. Consequently, the mechanical response to stress or imposed extension
requires the scale-dependent renormalized parameters generated along the
RG flow.

The NPRG provides a natural framework for following this evolution.
It constructs a continuous family of effective theories labeled by a
momentum scale $k$. At a given scale, fluctuations with momenta larger than roughly
$k$ have already been incorporated, whereas the longer-wavelength
modes remain to be integrated. The corresponding effective average
action $\Gamma_k$ therefore interpolates between the microscopic
elastic theory and the full effective theory~\cite{wetterich93,berges02}. NPRG
implementations of this strategy have been used for the flat and
crumpling sectors of polymerized membranes and for several extensions
of the membrane problem~\cite{kownacki09,coquand16a,coquand18}, including a recent embedding-field NPRG treatment of graphene bilayers~\cite{delzescaux26}.

A central feature of the present formulation is that this evolution
is described directly in terms of the embedding field. The
geometrical structure of the elastic theory therefore remains
explicit throughout the flow. In particular, the preferred flat configuration remains explicit, and
the position of the flat minimum can itself evolve with the RG scale.

\subsection{Effective average action: definition and truncation}

We now briefly recall the construction of the effective average
action. From this point on, we work with the dimensionless statistical
action
\begin{equation}
S[\mathbf R]
=
\beta\,\mathcal F_0[\mathbf R],
\qquad
\beta=(k_B T)^{-1},
\label{eqStatisticalAction}
\end{equation}
and absorb the corresponding thermal factors into the couplings of
the RG action. In using the mean-field functional $\mathcal F_0$ as
microscopic input, its reference squared extension must be understood as
the bare value $\rho_{\Lambda}^{(0)}$; this is not, in general, the
renormalized spontaneous value $\rho_{\rm sp}=\lim_{k\to0}\rho_k^{(0)}$.
The symbol $\rho_{\rm sp}$ in Sec.~II referred to the mean-field
spontaneous extension, whereas in the NPRG results below it denotes the
physical infrared spontaneous extension. Accordingly, stresses and
elastic coefficients appearing from this point onward in $\Gamma_k$
are expressed in statistical-action units. In particular, the stress variable entering the RG equations is
$\beta$ times the thermodynamic stress of Sec.~II. To avoid multiplying
notation, we continue to denote this rescaled quantity by
$\sigma^{\rm ext}$ (and the corresponding running response by $\tau_k$).
The physical stress is recovered as
$\sigma^{\rm ext}_{\rm phys}=k_B T\,\sigma^{\rm ext}$. Since the
temperature is fixed along the RG flow, this constant conversion does not
affect any RG eigenvalue or scaling exponent.

The NPRG implements Wilson's idea of integrating fluctuations
progressively according to their wavevector. To this end, one adds to
$S[\mathbf R]$ a quadratic infrared regulator
\begin{align}
\Delta S_k[\mathbf R]
&=
\frac12
\int_{\mathbf q}
R_i(\mathbf q)\,
R_{k,ij}(\mathbf q)\,
R_j(-\mathbf q),
\label{eqRegulatorTerm}\\
\int_{\mathbf q}
&\equiv
\int\frac{d^Dq}{(2\pi)^D}.
\label{eqMomentumMeasure}
\end{align}
Here Latin indices $i,j=1,\ldots,d$ refer to embedding-space
components. We choose a regulator diagonal in embedding space,
\begin{equation}
R_{k,ij}(\mathbf q)
=
\delta_{ij}R_k(q).
\label{eqRegulatorDiagonal}
\end{equation}
Its role is to suppress fluctuations with $q\lesssim k$ while leaving
modes with $q\gg k$ essentially unaffected.

The regulated partition function in the presence of an external
source $\mathbf J$ is
\begin{equation}
\begin{split}
\mathcal Z_k[\mathbf J]
=
\int\mathcal D\mathbf R\,
\exp\Bigg[
&-S[\mathbf R]
-\Delta S_k[\mathbf R]\\
&+\int_{\mathbf q}
\mathbf J(\mathbf q)\cdot\mathbf R(-\mathbf q)
\Bigg],
\end{split}
\label{eqZk}
\end{equation}
and we define
\begin{equation}
W_k[\mathbf J]
=
\ln\mathcal Z_k[\mathbf J].
\end{equation}
The average embedding field is
\begin{equation}
r_i(\mathbf q)
=
\frac{\delta W_k}
{\delta J_i(-\mathbf q)}.
\label{eqAverageField}
\end{equation}

The effective average action is defined through the modified Legendre
transform
\begin{equation}
\Gamma_k[\mathbf r]
=
-W_k[\mathbf J]
+
\int_{\mathbf q}
\mathbf J(\mathbf q)\cdot\mathbf r(-\mathbf q)
-
\Delta S_k[\mathbf r].
\label{eqModifiedLegendre}
\end{equation}
The subtraction of $\Delta S_k$ ensures that $\Gamma_k$ interpolates
between the microscopic statistical action and the full effective
action:
\begin{equation}
\Gamma_{k=\Lambda}
\simeq
S,
\qquad
\Gamma_{k\to0}
=
\Gamma,
\label{eqEAAlimits}
\end{equation}
where $\Lambda$ denotes the ultraviolet scale and $\Gamma$ is the full
effective action.

At finite RG scale, $\Gamma_k$ is the regulator-dependent effective average action, not yet either thermodynamic potential. Its infrared limit $\Gamma$ generates both $F_e$ and $F_\sigma$: evaluating the homogeneous sector at the imposed extension gives the constrained free energy $F_e(e)$, whereas minimizing $F_e(e)-\sigma e$ over $e$ gives the equilibrium stress-controlled potential $F_\sigma(\sigma)$, as in Eqs.~(\ref{eqFeDefinition})--(\ref{eqLegendre1}). The same $\Gamma_k$ is used for both mechanical prescriptions.

The scale dependence of $\Gamma_k$ is governed by the exact Wetterich
equation,
\begin{align}
\partial_t\Gamma_k[\mathbf r]
&=
\frac12
\mathrm{Tr}
\left[
\partial_tR_k
\left(
\Gamma_k^{(2)}[\mathbf r]+R_k
\right)^{-1}
\right],
\label{eqWett}
\end{align}
where $t=\ln(k/\Lambda)$ and $\Gamma_k^{(2)}$ denotes the two-point one-particle-irreducible
vertex,
\begin{equation}
\Gamma_{k,ij}^{(2)}
[\mathbf r;\mathbf p,\mathbf q]
=
\frac{\delta^2\Gamma_k[\mathbf r]}
{\delta r_i(\mathbf p)\,
 \delta r_j(\mathbf q)}.
\label{eqGamma2Def}
\end{equation}

For crystalline membranes, the Gaussian flexural propagator behaves
as $q^{-4}$. A convenient Litim-type regulator adapted to this
dispersion is therefore~\cite{litim01}
\begin{equation}
R_k(q)
=
Z_k
\left(
k^4-q^4
\right)
\Theta(k^2-q^2).
\label{eqcut}
\end{equation}
The factor $Z_k$ gives the regulator the same normalization as the
running $q^4$ contribution to the inverse flexural propagator.

Although Eq.~(\ref{eqWett}) is exact, solving it requires restricting
the functional form of $\Gamma_k$. We choose a truncation that retains
the same rotationally invariant elastic structure as
Eq.~(\ref{action1}), while allowing both its
coefficients and the position of its flat minimum to evolve with the
RG scale:
\begin{equation}
\begin{aligned}
\Gamma_k[\mathbf r]
={}&\int d^D x\,\Bigg[
\frac{Z_k}{2}\bigl(\partial_\alpha^2\mathbf r\bigr)^2
+\frac{\lambda_k}{2}u_{\alpha\alpha,k}^2 +\mu_k u_{\alpha\beta,k}u_{\alpha\beta,k} 
\Bigg]  \\
& \hspace{1.5cm}  +O\!\left(\partial^6,\ldots\right)
+O\!\left((\partial\mathbf r)^6,\ldots\right),
\end{aligned}
\label{eqFNPRG}
\end{equation}
where the running strain tensor is
\begin{equation}
u_{\alpha\beta,k}[\mathbf r]
=
\frac12
\left(
\partial_\alpha\mathbf r\cdot\partial_\beta\mathbf r
-
\rho_k^{(0)}\delta_{\alpha\beta}
\right).
\label{eqRunningStrain}
\end{equation}

Comparison of Eqs.~(\ref{action1}) and
(\ref{eqFNPRG}) makes the physical meaning of the truncation
transparent. The coefficient of the bending term, the elastic moduli,
and the position of the spontaneous flat minimum are all allowed to
evolve along the flow. The running bulk modulus is
\begin{equation}
K_k
=
\lambda_k+\frac{2\mu_k}{D},
\label{eqRunningBulk}
\end{equation}
and the anomalous dimension associated with the bending sector is
defined as
\begin{equation}
\eta_k
=
-\partial_t\ln Z_k.
\label{eqeta}
\end{equation}

Here $\rho_k^{(0)}\equiv(\zeta_k^{(0)})^2$ denotes the squared spontaneous flat extension selected by
the \emph{source-free, unconstrained} effective average action at the
scale $k$. Its infrared limit is the physical spontaneous value,
\begin{equation}
\lim_{k\to0}\rho_k^{(0)}=\rho_{\rm sp}.
\label{eqZetaIR}
\end{equation}
The linear factor $\zeta_k^{(0)}=\sqrt{\rho_k^{(0)}}$ is used only when writing the corresponding embedding configuration. By contrast, the imposed extension $\rho_{\rm ext}$ and the external stress $\sigma^{\rm ext}$ are control parameters defining the mechanical ensemble. They specify the external mechanical control condition.

The NPRG flow describes how the intrinsic elastic theory evolves as
fluctuations are integrated out, while the isometric and isotensional
conditions specify how this running theory is constrained. Thus the
two ensembles are constructed from the same
$\Gamma_k$, but with different prescriptions according to whether
extension or stress is externally held fixed.

The truncation Eq.~(\ref{eqFNPRG}) preserves rotational invariance
manifestly because it is expressed directly in terms of the embedding
field $\mathbf r$, and it is nonperturbative in the Lam\'e couplings
$\lambda_k$ and $\mu_k$. Its accuracy in the flat phase has been tested
against substantially richer NPRG truncations. A systematic field expansion
including operators up to eighth order in powers of $\partial_\alpha\mathbf r$
leaves the flat-phase flow obtained at quartic order unchanged within that
expansion~\cite{essafi14}. Complementary approaches that retain the full
momentum dependence of the elastic vertices, rather than relying on a local
derivative expansion, give a flat-phase anomalous exponent
$\eta\simeq0.85$~\cite{braghin10,hasselmann11}, essentially identical to
the value $\eta\simeq0.849$ obtained with the simpler truncation of
Kownacki and Mouhanna~\cite{kownacki09}. These comparisons show that the
leading embedding-field truncation captures the infrared flat-phase
scaling with very good quantitative accuracy.

To define the running flat minimum unambiguously, introduce the scale-dependent homogeneous configuration
\begin{equation}
\mathbf r_0^k(\mathbf x)
=
\zeta_k^{(0)}\,x^\alpha\mathbf e_\alpha
=
\sqrt{\rho_k^{(0)}}\,x^\alpha\mathbf e_\alpha.
\label{eqRunningFlatConfiguration}
\end{equation}
More generally, on a homogeneous trial background
\(\mathbf r_0(\mathbf x;\rho)=\sqrt{\rho}\,x^\alpha\mathbf e_\alpha\), the running potential is
\begin{equation}
U_k(\rho)
=
\frac{D^2}{8}K_k\left(\rho-\rho_k^{(0)}\right)^2.
\label{eqUkGeneric}
\end{equation}
A naive condition \(\delta\Gamma_k/\delta r_i=0\) is not sufficient to determine $\rho_k^{(0)}$: because the action depends on the embedding field only through its derivatives, translational invariance makes that condition true for any homogeneous configuration of the form above. The flat minimum must instead be defined by stationarity with respect to the tangent field; see, e.g.,~\cite{delzescaux26},
\begin{equation}
\left.
\frac{\delta\Gamma_k[\mathbf r]}
{\delta\!\left(\partial_\alpha r_i\right)}
\right|_{\mathbf r=\mathbf r_0^k}
=0.
\label{eqZetaStationarity}
\end{equation}
Within the present derivative-expansion truncation, when it is evaluated on the homogeneous family of flat backgrounds $\mathbf r_0(\mathbf x;\rho)=\sqrt{\rho}\,x^\alpha\mathbf e_\alpha$, this condition is equivalent to
\begin{equation}
\left.
\frac{\partial U_k}{\partial\rho}
\right|_{\rho=\rho_k^{(0)}}=0,
\label{eqRhoStationarity}
\end{equation}
and therefore selects the running extension without the translational ambiguity. Taking an RG-time derivative of Eq.~(\ref{eqZetaStationarity}) is the appropriate starting point for the flow of $\rho_k^{(0)}$.

At the running flat minimum, the regulated inverse propagators in the
flexural, transverse in-plane, and longitudinal in-plane sectors are
\begin{align}
G^{-1}_{h,k}(q)
&=
Z_kq^4+R_k(q),
\\
G^{-1}_{u,T,k}(q)
&=
Z_kq^4
+
\rho_k^{(0)}\mu_kq^2
+
R_k(q),
\\
G^{-1}_{u,L,k}(q)
&=
Z_kq^4
+
\rho_k^{(0)}
(\lambda_k+2\mu_k)q^2
+
R_k(q).
\label{eqFlatPropagators}
\end{align}
The in-plane modes thus carry $q^2$ restoring terms proportional to
$\rho_k^{(0)}$ and are therefore less infrared singular than the $q^4$
flexural sector. The flexural modes remain massless at the flat minimum.
This separation underlies the infrared form of the flat-phase RG flow
discussed next.

\subsection{Renormalization group flow}

		\subsubsection{The elastic coupling constants}

			The running couplings can be defined unambiguously from suitable momentum derivatives of the two-point 1PI vertex $\Gamma^{(2)}_k$ as follows:
			\begin{equation}
			\label{eqcc}
				\begin{split}
					Z_k &= \lim_{\mathbf p\rightarrow0}\frac{1}{2}\frac{d^2}{d(p^2)^2}\Big\{\Gamma^{(2)}_{k,D+1,D+1}
					\big[\mathbf r;\mathbf p,-\mathbf p\big]\Big\}\bigg|_{\mathbf r_0^k} \\
					\mu_k &= \frac{1}{\rho_k^{(0)}}\left.\frac{\partial}{\partial p_\perp^2}\Gamma^{(2)}_{k,DD}\big[\mathbf r;\mathbf p,-\mathbf p\big]\right|_{\mathbf p=0,\,\mathbf r=\mathbf r_0^k}, \\
                    \lambda_k &= \frac{1}{\rho_k^{(0)}}\left.\frac{\partial}{\partial p_D^2}\Gamma^{(2)}_{k,DD}\big[\mathbf r;\mathbf p,-\mathbf p\big]\right|_{\mathbf p=0,\,\mathbf r=\mathbf r_0^k}-2\mu_k \,,
				\end{split}
			\end{equation}
			where $\mathbf r_0^k(\mathbf x)=\sqrt{\rho_k^{(0)}}\,x^\alpha\mathbf e_\alpha$ is the running flat configuration defined in Eq.~(\ref{eqRunningFlatConfiguration}). We have chosen the embedding-space axes so that the first $D$ directions span the average tangent plane. In these projections $p_\perp^2\equiv\sum_{\alpha=1}^{D-1}p_\alpha^2$ and $p^2=p_\perp^2+p_D^2$, and each derivative is taken with the other momentum component held at zero. To quadratic order, the two components entering these projections are
\begin{equation}
\begin{aligned}
\Gamma^{(2)}_{k,D+1,D+1}(\mathbf p)
&=Z_k(p_\perp^2+p_D^2)^2,\\
\Gamma^{(2)}_{k,DD}(\mathbf p)
&=Z_k(p_\perp^2+p_D^2)^2\\
&\quad+\rho_k^{(0)}\big[\mu_k p_\perp^2
+(\lambda_k+2\mu_k)p_D^2\big].
\end{aligned}
\label{eqAuditInPlaneProjection}
\end{equation}
The first component determines $Z_k$ through its $p^4$ coefficient. In the second, the longitudinal derivative gives $\lambda_k+2\mu_k$, while the transverse derivative gives $\mu_k$.

			The renormalization-group flow equations then follow from Eq.~(\ref{eqWett}) and are best expressed in terms of dimensionless variables, denoted by an overbar, using the running field normalization $Z_k$ explicitly:
\begin{equation}
\begin{aligned}
\mu_k
&=Z_k^2 k^{4-D}\overline\mu_k,
\\[0.25ex]
\lambda_k
&=Z_k^2 k^{4-D}\overline\lambda_k,
\\[0.25ex]
K_k
&=Z_k^2 k^{4-D}\overline K_k,
\\[0.25ex]
\rho_k^{(0)}
&=Z_k^{-1}k^{D-2}\overline\rho_k.
\end{aligned}
\label{eqDimensionlessDefinitions}
\end{equation}
The same convention is used for $\overline b_k$ (see below). Since $\eta_k=-\partial_t\ln Z_k$, these definitions are exact at every running scale $k$, while the corresponding beta functions naturally involve the running anomalous dimension $\eta_k$. At a fixed point, where $\eta_k\to\eta$ and $Z_k\sim k^{-\eta}$, they reduce to the usual asymptotic power-law scaling forms involving the constant fixed-point exponent $\eta$.
For the present purposes we use the flat-phase flow equations, corresponding to the limit $\overline{\rho}_k\rightarrow +\infty$; the full derivation is given in Ref.~\cite{kownacki09}.
Indeed, from Eq.~(\ref{eqDimensionlessDefinitions}), this limit is compatible with $\rho_k^{(0)}$ reaching a finite nonzero value as $k\rightarrow0$.
Physically, $\rho_{k\to0}^{(0)}=\rho_{\rm sp}>0$ is a signature of the symmetry-broken flat phase and its long-range orientational order~\cite{coquand19ssb}.
			Under these conditions, the flow equations derived by Kownacki and Mouhanna~\cite{kownacki09} reduce to
			\begin{equation}
			\label{eqRGflat}
				\begin{split}
					\partial_t\overline{\mu}_k & = (D-4+2\eta_k)\overline{\mu}_k + \frac{8v_D}{D(D+2)}\,d_c\,\overline{\mu}_k^2\,l_{200}^{D+4} \\
					\partial_t\overline{b}_k & = (D-4+2\eta_k)\overline{b}_k + \frac{4v_D(D+1)}{D(D+2)}\,d_c\,\overline{b}_k^2\,l_{200}^{D+4} \,,
				\end{split}
			\end{equation}
			where $d_c = d-D$ is the codimension of the membrane, $v_D=[2^{D+1}\pi^{D/2}\Gamma(D/2)]^{-1}$ is the standard angular factor arising from the $D$-dimensional momentum integration,
			and the second Lam\'e coefficient $\lambda$ is replaced by the combination $b = \mu(D\lambda + 2\mu)/(\lambda+2\mu)$,
			which is better suited to the description of the flat phase.

			The threshold functions $l_{a00}^{D+s}$ encode the remaining loop integrals in Eq.~(\ref{eqWett}); they are defined by
			\begin{equation}
\label{eqTh}
l_{a00}^{D+s}
=
-\frac{Z_k^a k^{4a-D-s}}{4v_D}\,\widehat{\partial}_t
\int\frac{d^Dq}{(2\pi)^D}
\frac{q^s}{\bigl[Z_k q^4 + R_k(q)\bigr]^a},
\end{equation}
where the prefactor makes $l_{a00}^{D+s}$ dimensionless and the operator $\widehat{\partial}_t$ acts only on the cutoff function $R_k(q)$.
			For the $\Theta$-shaped cutoff of Eq.~(\ref{eqcut}), they reduce to
			\begin{equation}
			\label{eqTh2}
				l_{a00}^{D+s} = \frac{4a}{D+s}-\eta_k\,\frac{4a}{(D+s)(D+4+s)}\,.
			\end{equation}
			Finally, the anomalous dimension can be computed from Eq.~(\ref{eqeta}). For the $\Theta$-shaped cutoff, its general expression simplifies considerably. Introducing the combination
			\begin{equation}
\mathcal C_k
\equiv
\overline b_k+(D-2)\overline\mu_k,
\end{equation}
one obtains
\begin{equation}
\eta_k
=
\frac{
32v_D(D+4)(D+1)\mathcal C_k
}{
D^2(D+2)(D+4)
+
32v_D(D+1)\mathcal C_k
}.
\label{eqetak}
\end{equation}

			Equations~(\ref{eqRGflat})--(\ref{eqetak}) determine the flat-phase scaling of the elastic moduli.

			First, solutions of Eqs.~(\ref{eqRGflat})--(\ref{eqetak}) generally flow toward the main attractive fixed point $\mathbf{P}_4$ as $k\rightarrow0$.
			This fixed point describes an anomalous scaling of the elastic moduli of the membrane with the size $L$ of the system,
			characterized by the fixed-point value of the anomalous dimension. In what follows we denote this fixed-point value simply by $\eta$, while $\eta_k$ always denotes the running anomalous dimension. Thus $\kappa\sim L^{\eta}$ and $\mu, b \sim L^{-\eta_u}$, with
			$\eta_u=4-D-2\eta$.
			Hence, because of thermal fluctuations, crystalline membranes in the flat phase are harder to bend but easier to stretch.

			For physical membranes, with $D=2$ and $d=3$, the NPRG estimate is $\eta\simeq0.85$~\cite{kownacki09}, so that this effect is quite significant.

			A second fixed point, $\mathbf{P}_3$, lies on the vanishing-compression-modulus boundary and satisfies $\eta_3=0$ in $D=2$, while its value is nontrivial in other dimensions.
			Although its direct experimental relevance is unclear, this boundary fixed point has different symmetry properties and provides a useful check of the renormalization-group structure discussed below.

		\subsubsection{Flow of the extension parameter}

			As emphasized above, $\rho_k^{(0)}$ is defined by the tangent-field stationarity condition Eq.~(\ref{eqZetaStationarity}), or equivalently by Eq.~(\ref{eqRhoStationarity}) within the present truncation. Taking a $t$ derivative of that condition and using the Wetterich equation yields, in the flat-phase limit,
			\begin{equation}
			\label{eqRGzeta}
				\partial_t\overline{\rho}_k = -(D-2+\eta_k)\overline{\rho}_k + \frac{4v_D}{D}\,d_c\,l_{100}^{D+2}\,.
			\end{equation}
			Integrating Eq.~(\ref{eqRGzeta}) with the anomalous dimension of Eq.~(\ref{eqetak}) and the elastic-coupling flows of Eq.~(\ref{eqRGflat}) determines the physical spontaneous squared extension $\rho_{\rm sp}=\rho_{k\to0}^{(0)}$ including thermal fluctuations. A decrease in the spontaneous squared extension $\rho_{\rm sp}$ reflects the fluctuation-induced contraction of the membrane.

An additional advantage of keeping $\rho_k^{(0)}$ explicit is that its
renormalization can be followed directly. In the standard $\varepsilon=4-D$
formulation of the flat phase, the same homogeneous extension is encoded
in the prescribed flat reference configuration, through the expansion
\begin{equation}
\mathbf r-\mathbf r_0=\mathbf u+\mathbf h,
\end{equation}
so that the homogeneous extension is absorbed into the choice of
$\mathbf r_0$. The explicit flow equation for $\rho_k^{(0)}$ makes this
renormalization directly accessible in the present parametrization. Its large-codimension limit $d_c\gg1$ has been examined in the large-$d$ treatment of David and Guitter~\cite{davidguitter88} and in the subsequent NPRG analysis of Kownacki and Mouhanna~\cite{kownacki09}. Since
$\eta=O(1/d_c)$, the leading-order result follows by setting
$\eta\to0$ in Eq.~(\ref{eqRGzeta}). In $D=2$, one then obtains~\cite{kownacki09}
\begin{equation}
\partial_t\overline{\rho}_k
\simeq
\frac{d_c}{4\pi}\,.
\end{equation}
This result is in agreement with Ref.~\cite{davidguitter88}.

The flow of the spontaneous extension also determines its fluctuation-induced thermal contraction. For $D=2$, with a constant bending rigidity $\kappa$, the harmonic estimate is
\begin{equation*}
\rho_{\rm sp}(T)\simeq\rho_{\rm sp}(0)
-\frac{k_B T d_c}{4\pi\kappa}
\ln\!\left(\frac{\Lambda}{k_{\min}}\right).
\end{equation*}
Allowing for the scale dependence of the bending rigidity, the leading flexural contribution takes the form
\begin{equation}
\label{eqRhoTemperature}
\rho_{\rm sp}(T)\simeq\rho_{\rm sp}(0)
-\frac{k_B T d_c}{4\pi}
\int_{k_{\min}}^{\Lambda}\frac{dq}{q\,\kappa_R(q)},
\end{equation}
where $\kappa_R(q)$ is the scale-dependent bending rigidity and $k_{\min}$ is the infrared cutoff ($k_{\min}\sim L^{-1}$ for a system of size $L$). For the estimates below, $\kappa=\kappa_R(\Lambda)$, the bare Lam\'e coefficients, and the assumed scaling profile of $\kappa_R(q)$ (including $\eta$) are held fixed when differentiating with respect to $T$. We define
\begin{equation*}
\alpha_\rho\equiv\frac{\partial\rho_{\rm sp}}{\partial T},
\qquad
\alpha_A=\frac{\alpha_\rho}{\rho_{\rm sp}},
\end{equation*}
where $\alpha_A$ is the normalized projected-area thermal-expansion coefficient. In the harmonic approximation, $\kappa_R(q)=\kappa$, Eq.~(\ref{eqRhoTemperature}) gives~\cite{burmistrov16}
\begin{equation*}
\alpha_\rho\simeq -\frac{k_B d_c}{4\pi\kappa}
\ln\!\left(\frac{\Lambda}{k_{\min}}\right).
\end{equation*}
For anomalous elasticity, taking $\kappa_R(q)\simeq\kappa(q/\Lambda)^{-\eta}$ in the same estimate gives~\cite{burmistrov16,gornyi17}
\begin{equation*}
\begin{aligned}
\rho_{\rm sp}(T)-\rho_{\rm sp}(0)
&\simeq-\frac{k_B T d_c}{4\pi\kappa\eta}
\left[1-\left(\frac{k_{\min}}{\Lambda}\right)^\eta\right],\\
\alpha_\rho&\sim-\frac{k_B d_c}{4\pi\kappa\eta}
\qquad (k_{\min}\ll\Lambda).
\end{aligned}
\end{equation*}
A complementary fixed-$\eta$ estimate within the present NPRG truncation follows from Eq.~(\ref{eqRGzeta}) once the elastic couplings have reached the flat-phase fixed point. In $D=2$, it gives~\cite{kownacki09}
\begin{equation*}
\begin{aligned}
\partial_t\overline\rho_k&\simeq-\eta\overline\rho_k
 +\frac{d_c}{4\pi}\left(1-\frac\eta8\right),\\
\alpha_\rho&\simeq-\frac{k_B d_c}{4\pi\kappa\eta}
\left(1-\frac\eta8\right).
\end{aligned}
\end{equation*}
These are scaling estimates for thermal fluctuations; a material-specific temperature dependence requires the full temperature-dependent flow and the corresponding bare elastic parameters.

	\subsection{Fluctuation operators about a mechanically constrained flat configuration}

We evaluate the effective average action~(\ref{eqFNPRG}) on homogeneous flat backgrounds parametrized by their squared extension $\rho$, with the running spontaneous value $\rho_k^{(0)}$, defined by Eq.~(\ref{eqRhoStationarity}), as the reference point. The corresponding quadratic fluctuation operators characterize the response about each background.

As in Sec.~II, the homogeneous flat background is written as
\begin{equation}
\mathbf r_0(\mathbf x;\rho)
=
\sqrt{\rho}\,x^\alpha\mathbf e_\alpha,
\label{eqConstrainedFlatConfiguration}
\end{equation}
and its mismatch with respect to the running spontaneous minimum is defined by
\begin{equation}
\Delta\rho_k(\rho)
\equiv
\rho-\rho_k^{(0)}.
\label{eqRunningExtensionMismatch}
\end{equation}
On this background, $u_{\alpha\beta,k}=\Delta\rho_k\,\delta_{\alpha\beta}/2$. The running potential is given by Eq.~(\ref{eqUkGeneric}). The homogeneous strain relative to the running minimum is
\begin{equation}
e_k(\rho)
=
\frac{D}{2}\,\Delta\rho_k(\rho).
\label{eqRunningHomogeneousStrain}
\end{equation}
Its conjugate isotropic stress (see Eq.~(\ref{eqScalarStrain})) is
\begin{equation}
\tau_k(\rho)
=
\frac{\partial U_k}{\partial e_k}
=
\frac{D}{2}K_k\,\Delta\rho_k(\rho)
=
\frac{D}{2}K_k
\left(
\rho-\rho_k^{(0)}
\right).
\label{eqStressFromConstrainedConfiguration}
\end{equation}
Thus the same relation is used in the two ensembles in opposite ways. In the isometric ensemble one fixes $\rho=\rho_{\rm ext}$ and $\tau_k$ is the internal response. In the isotensional ensemble one fixes the external stress, and the equilibrium flat configuration $\rho=\rho_{{\rm eq},k}$ is selected by the condition $\tau_k=\sigma^{\rm ext}$.

Equation~(\ref{eqStressFromConstrainedConfiguration}) determines the
homogeneous mechanical response. The additional information needed for the fluctuation analysis is the quadratic operator for both the in-plane phonons $\mathbf u$ and the $d_c$ out-of-plane flexurons $\mathbf h$ about a flat background at a possibly nonzero stress. Their displacement fields enter together in the expansion
\begin{equation*}
\mathbf r(\mathbf x)=\mathbf r_0(\mathbf x;\rho)
+u^\alpha(\mathbf x)\mathbf e_\alpha
+h^a(\mathbf x)\mathbf n_a,
\end{equation*}
where \(\{\mathbf n_a\}_{a=1}^{d_c}\) is an orthonormal basis normal to
the reference plane. Writing \(\mathbf u=u^\alpha\mathbf e_\alpha\) and
\(\mathbf h=h^a\mathbf n_a\), the strain tensor through quadratic order is
\begin{equation*}
\begin{split}
u_{\alpha\beta,k}
={}&\frac{\Delta\rho_k}{2}\delta_{\alpha\beta}
+\frac{\sqrt\rho}{2}\bigl(\partial_\alpha u_\beta
+\partial_\beta u_\alpha\bigr)\\
&+\frac12\bigl(\partial_\alpha\mathbf u\cdot\partial_\beta\mathbf u
+\partial_\alpha\mathbf h\cdot\partial_\beta\mathbf h\bigr).
\end{split}
\end{equation*}
Let $u^{\mathrm{hom}}_{\alpha\beta,k}=\Delta\rho_k\delta_{\alpha\beta}/2$
denote the homogeneous strain, whose trace is
$e_k(\rho)=D\Delta\rho_k/2$ [Eq.~(\ref{eqRunningHomogeneousStrain})],
and let
$u^{\mathrm{quad}}_{\alpha\beta,k}=\bigl(\partial_\alpha\mathbf u\cdot\partial_\beta\mathbf u+
\partial_\alpha\mathbf h\cdot\partial_\beta\mathbf h\bigr)/2$
denote the term quadratic in the fluctuation fields.
Expanding the elastic energy to second order in these fields gives a
cross term between $u^{\mathrm{hom}}_{\alpha\beta,k}$ and
$u^{\mathrm{quad}}_{\alpha\beta,k}$.
The tensor $c_{\alpha\beta\gamma\delta,k}$ is the isotropic elasticity
tensor of Eq.~(\ref{eqElasticTensor}), with running Lam\'e coefficients.
Since
$c_{\alpha\beta\gamma\delta,k}u^{\mathrm{hom}}_{\alpha\beta,k}
=\tau_k(\rho)\delta_{\gamma\delta}$ by
Eq.~(\ref{eqStressFromConstrainedConfiguration}), this term is
\begin{equation*}
 c_{\alpha\beta\gamma\delta,k}
 u^{\mathrm{hom}}_{\alpha\beta,k}u^{\mathrm{quad}}_{\gamma\delta,k}
 =\frac{\tau_k(\rho)}{2}
 \left[(\partial_\alpha\mathbf u)^2
 +(\partial_\alpha\mathbf h)^2\right].
\end{equation*}
It therefore contributes $\tau_k(\rho)q^2$ to each quadratic inverse
propagator. Separately, the square of the term linear in the phonon
field, $\sqrt{\rho}(\partial_\alpha u_\beta+\partial_\beta u_\alpha)/2$,
gives the standard elastic contributions to the phonon inverse propagators:
$\rho\mu_k q^2$ in the transverse ($T$) sector and
$\rho(\lambda_k+2\mu_k)q^2$ in the longitudinal ($L$) sector.
Combining these terms with the bending contribution $Z_kq^4$ gives:
\begin{align}
\Gamma^{(2)}_{h,k}(q;\rho)
&=Z_kq^4+\tau_k(\rho)q^2,
\label{eqTransverseTwoPointVertexStress}\\
\Gamma^{(2)}_{u,T,k}(q;\rho)
&=Z_kq^4+\bigl[\rho\mu_k+\tau_k(\rho)\bigr]q^2,
\label{eqConstrainedPhononTransverse}\\
\Gamma^{(2)}_{u,L,k}(q;\rho)
&=Z_kq^4+\bigl[\rho(\lambda_k+2\mu_k)+\tau_k(\rho)\bigr]q^2.
\label{eqConstrainedPhononLongitudinal}
\end{align}
The flexural sector is particularly relevant for buckling: at the
spontaneous minimum its restoring force starts at order \(q^4\),
whereas compression introduces a negative \(q^2\) contribution
that destabilizes long wavelengths.

\subsection{Isotensional ensemble}

The thermodynamic control variable in this ensemble is the external stress. In the statistical-action units introduced above, the externally imposed stress is fixed (equivalently, the physical stress is fixed),
\begin{equation}
\tau_k=\sigma^{\rm ext},
\qquad
\partial_t\sigma^{\rm ext}=0.
\label{eqIsoTPrescription}
\end{equation}
The equilibrium flat configuration $\rho_{{\rm eq},k}$ is therefore determined by $\tau_k(\rho_{{\rm eq},k})=\sigma^{\rm ext}$. Using Eq.~(\ref{eqStressFromConstrainedConfiguration}), we obtain
\begin{equation}
\sigma^{\rm ext}
=
\frac{2}{D}
\left.
\frac{\partial U_k}{\partial\rho}
\right|_{\rho=\rho_{{\rm eq},k}}
=
\frac{D}{2}K_k
\left(
\rho_{{\rm eq},k}-\rho_k^{(0)}
\right).
\label{eqEOSisoT_RG}
\end{equation}
This condition is the running-scale counterpart of the mean-field equation of state Eq.~(\ref{eqEOSisoT_MF}). Equivalently,
\begin{equation}
\rho_{{\rm eq},k}
=
\rho_k^{(0)}
+
\frac{2\sigma^{\rm ext}}{D K_k}.
\label{eqEquilibriumConfigurationIsoT}
\end{equation}
The dimensionless representative of the imposed stress,
\begin{equation}
\overline{\sigma}^{\rm ext}_k
=
\frac{\sigma^{\rm ext}}{Z_k k^2},
\end{equation}
runs only because of canonical rescaling and field renormalization,
\begin{equation}
\partial_t
\overline{\sigma}^{\rm ext}_k
=
-(2-\eta_k)
\overline{\sigma}^{\rm ext}_k.
\label{eqIsoTDimensionlessFlow}
\end{equation}
The running spontaneous minimum has the infrared limit
$\rho_k^{(0)}\to\rho_{\rm sp}$, in agreement with the stress-free stationarity relation of Eq.~(\ref{eqEOSisoT_MF}). By contrast, the quadratic expression for $\rho_{{\rm eq},k}$ in
Eq.~(\ref{eqEquilibriumConfigurationIsoT}) should not be extrapolated
to $k\to0$ at fixed nonzero stress using the flat-phase scaling of
$K_k$. Indeed, the externally imposed stress is a relevant perturbation
of the flat-phase fixed point and introduces a crossover scale
$k_\sigma$, below which the corresponding anomalous scaling no longer
applies.

The stress term modifies the flexural propagator at sufficiently long wavelengths. More precisely, the dimensionless stress grows toward the infrared, and its crossover wavevector $k_\sigma$ is defined by
\begin{equation}
\left|
\overline{\sigma}^{\rm ext}_{k_\sigma}
\right|
\sim 1.
\end{equation}
The stress-controlled flexural crossover length $\xi_\sigma=k_\sigma^{-1}$ marks the balance between bending ($Z(q)q^4$) and stress ($\sigma q^2$) in the flexural spectrum. Using the dimensionless-stress flow in Eq.~(\ref{eqIsoTDimensionlessFlow}), at the flat-phase fixed point one obtains
\begin{equation}
\xi_\sigma
\sim
k_\sigma^{-1}
\sim
|\sigma^{\rm ext}|^{-\nu_\sigma},
\qquad
\nu_\sigma
=
\frac{1}{2-\eta}.
\label{eqNuIsoT}
\end{equation}
Under tension, $\xi_\sigma$ marks the flexural crossover; under compression, it characterizes the approach to the flat-state buckling instability.

The nonlinear equation of state is obtained by evaluating the running equation of state, Eq.~(\ref{eqEOSisoT_RG}), at the crossover scale $k_\sigma$. Since
\begin{equation}
K_k
\sim
k^{\,4-D-2\eta}
\end{equation}
near the flat-phase fixed point, one obtains
\begin{equation}
\left|
\rho_{\rm eq}-\rho_{\rm sp}
\right|
\sim
|\sigma^{\rm ext}|^{\frac{D-2+\eta}{2-\eta}}.
\label{eqAnomalousHooke}
\end{equation}
Equivalently,
\begin{equation}
|\sigma^{\rm ext}|
\sim
\left|
\rho_{\rm eq}-\rho_{\rm sp}
\right|^\theta,
\qquad
\theta
=
\frac{2-\eta}{D-2+\eta}.
\label{eqThetaExponent}
\end{equation}
For $D=2$ and $\eta\simeq0.85$, this gives $\theta\simeq1.35$.

The characteristic length can also be expressed in terms of the induced strain. Combining Eqs.~(\ref{eqNuIsoT}) and (\ref{eqAnomalousHooke}) gives
\begin{equation}
\xi_\sigma
\sim
\left|
\rho_{\rm eq}-\rho_{\rm sp}
\right|^{-\nu_e},
\qquad
\nu_e
=
\frac{1}{D-2+\eta}.
\label{eqNuStrainFromIsoT}
\end{equation}

\subsection{Isometric ensemble}

In the isometric ensemble the externally fixed quantity is the projected squared extension $\rho_{\rm ext}$, while the spontaneous minimum $\rho_k^{(0)}$ follows the free-membrane RG flow. Because the embedding-field formulation retains the homogeneous extension explicitly, the constrained response is described directly through $\rho_{\rm ext}$, $\rho_k^{(0)}$, and the induced stress. The analysis below is the homogeneous-sector projection of this theory and determines the stress--strain scaling conversion and the associated natural-variable exponents. The enlarged flexural-only RG space of Ref.~\cite{shankar21}, in which the homogeneous mode is represented by a global coupling $v$, provides a complementary reduced formulation discussed in Sec.~\ref{sec:SNcomparison}.

\begin{figure*}[t]
\centering
\includegraphics[width=0.94\textwidth]{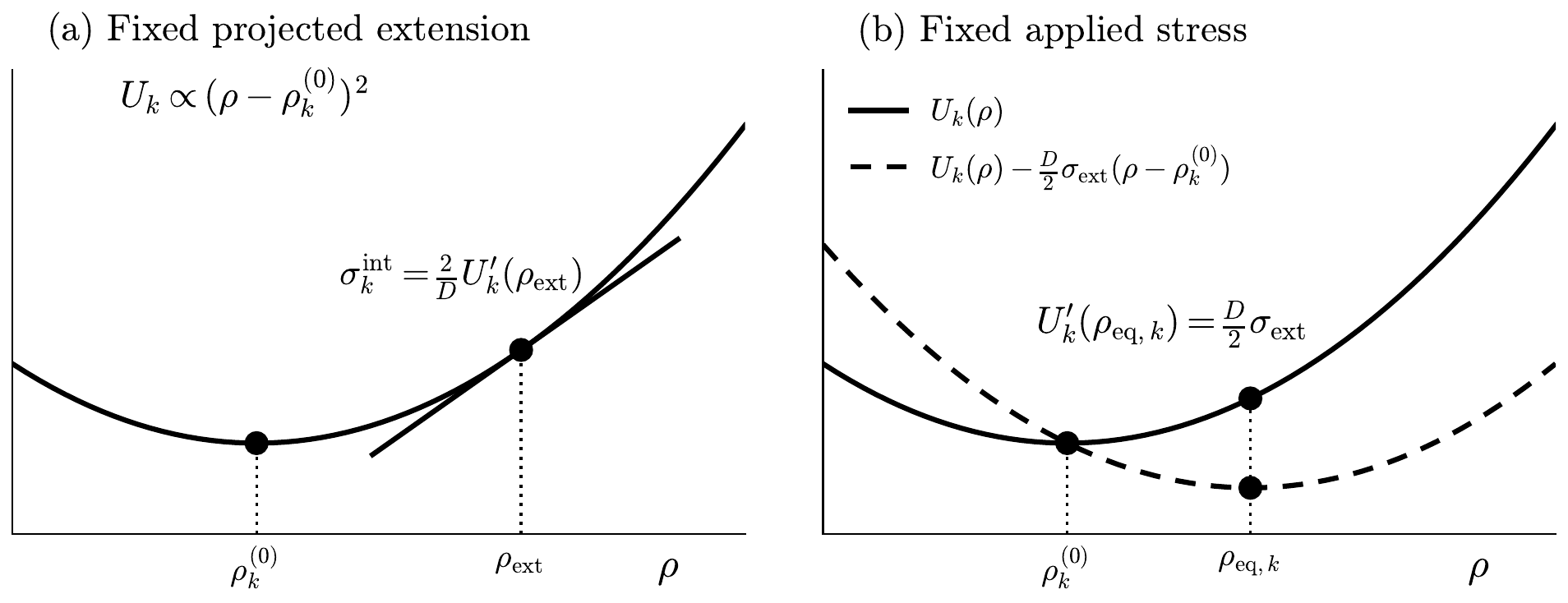}
\caption{Homogeneous quadratic potential $U_k(\rho)=D^2K_k(\rho-\rho_k^{(0)})^2/8$ at a fixed RG scale. (a) In the fixed-extension ensemble the frame selects $\rho_{\rm ext}$, and the tangent slope gives $\sigma_k^{\rm int}=(2/D)U_k'(\rho_{\rm ext})$; the stress vanishes at the spontaneous minimum. (b) At fixed applied stress, equilibrium minimizes $U_k(\rho)-(D/2)\sigma^{\rm ext}(\rho-\rho_k^{(0)})$, yielding $U_k'(\rho_{{\rm eq},k})=(D/2)\sigma^{\rm ext}$. The vertical offset of the tilted potential is immaterial. Curves are schematic; both panels show a tensile example.}
\label{fig:QuadraticPotentialEnsembles}
\end{figure*}

Using the homogeneous potential in Eq.~(\ref{eqUkGeneric}), the internal tensile response at the imposed extension is
\begin{equation}
\sigma_k^{\rm int}
=
\frac{2}{D}
\left.
\frac{\partial U_k}{\partial\rho}
\right|_{\rho=\rho_{\rm ext}}
=
\frac{D}{2}K_k
\left(
\rho_{\rm ext}-\rho_k^{(0)}
\right).
\label{eqEOSisoM_RG}
\end{equation}
Thus $\tau_k=\sigma_k^{\rm int}$ in this ensemble. A compressed frame, $\rho_{\rm ext}<\rho_k^{(0)}$, produces $\sigma_k^{\rm int}<0$, consistently with the buckling sign in Eq.~(\ref{eqTransverseTwoPointVertexStress}). In the infrared, removing the regulator at fixed $\rho_{\rm ext}$ recovers the fixed-extension free energy $F_e$ of Sec.~II. The two mechanical prescriptions for the same quadratic potential, selecting either the extension or the applied stress, are illustrated in Fig.~\ref{fig:QuadraticPotentialEnsembles}.

The isometric prescription holds $\rho_{\rm ext}$ fixed during the
RG evolution, while the spontaneous minimum $\rho_k^{(0)}$ is determined
from the same effective average action as in the isotensional calculation.

Taking the RG derivative of the homogeneous equation of state,
Eq.~(\ref{eqEOSisoM_RG}), at fixed imposed extension gives:
\begin{equation}
\boxed{\left.\partial_t\sigma_k^{\rm int}\right|_{\rho_{\rm ext}}
=\frac D2(\partial_tK_k)
(\rho_{\rm ext}-\rho_k^{(0)})
-\frac D2K_k\,\partial_t\rho_k^{(0)}.}
\label{eqIsoMStressFlow}
\end{equation}
Within the homogeneous quadratic-potential truncation, the RG flows
of $K_k$ and $\rho_k^{(0)}$ determine the scale dependence of the
induced stress. For $D>1$, the definition
$\overline b_k=\overline\mu_k(D\overline\lambda_k+2\overline\mu_k)/
(\overline\lambda_k+2\overline\mu_k)$ implies
\begin{equation}
\overline K_k
=\overline\lambda_k+\frac{2}{D}\overline\mu_k
=\frac{2(D-1)\overline\mu_k\overline b_k}
{D(D\overline\mu_k-\overline b_k)}.
\label{eqIsoMKBulkFromB}
\end{equation}
Differentiating this expression and substituting both beta functions
in Eq.~(\ref{eqRGflat}) gives, within the flat-phase approximation,
\begin{equation}
\boxed{\partial_t\overline K_k
=(D-4+2\eta_k)\overline K_k
+2v_Dd_c\overline K_k^{\,2}\,l_{200}^{D+4}(0).}
\label{eqIsoMKBeta}
\end{equation}
With the dimensionless definitions of
Eq.~(\ref{eqDimensionlessDefinitions}), we introduce the frame variable
$\overline\rho_{{\rm ext},k}=Z_k k^{2-D}\rho_{\rm ext}$.
The isometric protocol keeps $\rho_{\rm ext}$ fixed. Using
$\eta_k=-\partial_t\ln Z_k$, its dimensionless counterpart therefore
obeys
\begin{equation*}
\partial_t\overline\rho_{{\rm ext},k}
=-(D-2+\eta_k)\overline\rho_{{\rm ext},k}.
\end{equation*}
Expressed in terms of these dimensionless variables, the equation of
state~(\ref{eqEOSisoM_RG}) reads
\begin{equation}
\overline\sigma_k^{\rm int}
\equiv\frac{\sigma_k^{\rm int}}{Z_k k^2}
=\frac D2\overline K_k
(\overline\rho_{{\rm ext},k}-\overline\rho_k).
\label{eqIsoMDimensionlessEOS}
\end{equation}
Combining the spontaneous-extension flow~(\ref{eqRGzeta}) with the
fixed-frame scaling gives
\begin{equation*}
\begin{aligned}
\partial_t(\overline\rho_{{\rm ext},k}-\overline\rho_k)
={}&-(D-2+\eta_k)
(\overline\rho_{{\rm ext},k}-\overline\rho_k)\\
&-\frac{4v_Dd_c}{D}\,l_{100}^{D+2}(0).
\end{aligned}
\end{equation*}
Differentiating the dimensionless equation of state, Eq.~(\ref{eqIsoMDimensionlessEOS}), with respect to $t$ now yields
\begin{align*}
\partial_t\overline\sigma_k^{\rm int}
={}&\frac{\partial_t\overline K_k}{\overline K_k}\overline\sigma_k^{\rm int}
+\frac D2\overline K_k\,\partial_t(\overline\rho_{{\rm ext},k}-\overline\rho_k)\\
={}&\left[\tfrac{\partial_t\overline K_k}{\overline K_k}-(D-2+\eta_k)\right]\overline\sigma_k^{\rm int}
-2v_Dd_c\overline K_k l_{100}^{D+2}(0).
\end{align*}
Substitution of Eq.~(\ref{eqIsoMKBeta}) then gives
\begin{equation}
\boxed{\begin{aligned}
\partial_t\overline\sigma_k^{\rm int}
={}&\big[-(2-\eta_k)
+2v_Dd_c\overline K_k l_{200}^{D+4}(0)\big]
\overline\sigma_k^{\rm int}\\
&-2v_Dd_c\overline K_k l_{100}^{D+2}(0).
\end{aligned}}
\label{eqIsoMStressBetaExplicit}
\end{equation}
This is the central fixed-extension stress-flow equation of the quadratic NPRG truncation. Its first term describes the scaling of an existing stress mismatch, while the stress-independent term records the RG displacement of the spontaneous minimum even if the induced stress vanishes at one intermediate scale. At the compressible flat-phase fixed point, the coefficient of the linear term reduces to $-(D-2+\eta)$, exactly the scaling coefficient of the renormalized tension perturbation derived by Guitter \emph{et al.}; see the explicit comparison in Sec.~\ref{secGuitterTwoField} and Appendix~\ref{app:GDdetails}. The inhomogeneous term explains why the two complete beta functions should not be identified.

We now extend the projection at the spontaneous minimum to a running
homogeneous potential $U_k(\rho)$ of general form, evaluated on the flat
backgrounds $\mathbf r_0(\mathbf x;\rho)$ of
Eq.~(\ref{eqConstrainedFlatConfiguration}).
The conjugate stress is defined as in Eq.~(\ref{eqEOSisoM_RG}) by
$\sigma_k(\rho)=(2/D)U_k'(\rho)$, the same quantity as $\tau_k(\rho)$ in Eq.~(\ref{eqStressFromConstrainedConfiguration}), and vanishes at the spontaneous
minimum by Eq.~(\ref{eqRhoStationarity}). It enters the flexural
inverse propagator through the $q^2$ term in
Eq.~(\ref{eqTransverseTwoPointVertexStress}). Thus the background extension controls the propagator through the slope of $U_k(\rho)$. For a general nonquadratic potential, the local elastic response also depends on the background extension through the curvature, $\partial_\rho\sigma_k(\rho)=(2/D)U_k''(\rho)$. These relations extend the quadratic illustration of Fig.~\ref{fig:QuadraticPotentialEnsembles}.
At fixed background extension $\rho$, the definition
$\sigma_k(\rho)=(2/D)U_k'(\rho)$ gives, upon differentiation with
respect to the RG time $t$,
\begin{equation}
\left.\partial_t\sigma_k(\rho)\right|_\rho
=\frac{2}{D}\,\partial_\rho
\left[\left.\partial_t U_k(\rho)\right|_\rho\right].
\label{eqIsoMPotentialProjection}
\end{equation}
Here $\rho$ is held fixed while the parameters and shape of the
running potential evolve. Equation~(\ref{eqIsoMPotentialProjection})
therefore relates the stress flow to the $\rho$ derivative of the
potential flow on the same background.

To evaluate its right-hand side, we project the Wetterich equation
(\ref{eqWett}) onto the homogeneous family
(\ref{eqConstrainedFlatConfiguration}). In the infrared flat-phase limit
$\overline\rho_k\to+\infty$, used for Eqs.~(\ref{eqRGflat}) and
(\ref{eqRGzeta}), the $d_c$ flexural modes provide the leading
contribution to the potential flow. Their inverse propagator is given by
Eq.~(\ref{eqTransverseTwoPointVertexStress}). Including the regulator
$R_k(q)$, the resulting homogeneous-potential flow is
\begin{equation}
\left.\partial_t U_k(\rho)\right|_{\rho}
=\frac{d_c}{2}\int_{\mathbf q}
\frac{\partial_t R_k(q)}
{Z_kq^4+\sigma_k(\rho)q^2+R_k(q)},
\label{eqIsoMPotentialLoop}
\end{equation}
where $\int_{\mathbf q}\equiv\int d^Dq/(2\pi)^D$ and the regulator
derivative $\partial_t R_k(q)$ is taken at fixed background and
couplings. Applying Eq.~(\ref{eqIsoMPotentialProjection}) to
Eq.~(\ref{eqIsoMPotentialLoop}) differentiates the stress-dependent
denominator with respect to $\rho$. Using
$\partial_\rho\sigma_k(\rho)=(2/D)U_k''(\rho)$ gives
\begin{equation}
\begin{aligned}
\left.\partial_t\sigma_k(\rho)\right|_{\rho}
={}&-\frac{d_c}{D}\,\partial_\rho\sigma_k(\rho)\\
&\times\int_{\mathbf q}
\frac{q^2\partial_t R_k(q)}
{[Z_kq^4+\sigma_k(\rho)q^2+R_k(q)]^2}.
\end{aligned}
\label{eqIsoMGeneralPotentialProjection}
\end{equation}
The factor $\partial_\rho\sigma_k(\rho)$ is the local curvature
of $U_k$ expressed in stress variables. For the quadratic potential
(\ref{eqUkGeneric}), Eq.~(\ref{eqEOSisoM_RG}) gives the constant
value $\partial_\rho\sigma_k=DK_k/2$, so that
Eq.~(\ref{eqIsoMGeneralPotentialProjection}) reduces to
\begin{equation}
\left.\partial_t\sigma_k(\rho)\right|_{\rho}
=-\frac{d_cK_k}{2}\int_{\mathbf q}
\frac{q^2\partial_t R_k(q)}
{[Z_kq^4+\sigma_k(\rho)q^2+R_k(q)]^2}.
\label{eqIsoMFlexuralProjection}
\end{equation}
The stress dependence in the flexural denominator then generates
contributions of higher order in $\rho-\rho_k^{(0)}$ when the flow is
expanded about the spontaneous minimum.

The threshold functions of Eqs.~(\ref{eqTh}) and (\ref{eqThs})
give the dimensionless form of this flow.
With $\overline\sigma_k(\rho)=\sigma_k(\rho)/(Z_k k^2)$ and
$\overline K_k=K_k k^{D-4}/Z_k^2$, Eq.~(\ref{eqIsoMFlexuralProjection})
becomes
\begin{equation}
\boxed{\left.\partial_t\overline\sigma_k(\rho)\right|_{\rho}
=-(2-\eta_k)\overline\sigma_k(\rho)
-2v_Dd_c\overline K_k\,
l_{100}^{D+2}\bigl(\overline\sigma_k(\rho)\bigr).}
\label{eqIsoMStressedThresholdFlow}
\end{equation}
In this equation the RG derivative is at fixed background $\rho$.
The stress-dependent thresholds satisfy, by their defining regulator
integrals,
\begin{equation}
\begin{aligned}
\frac{d}{d\overline\sigma}l_{100}^{D+2}(\overline\sigma)
&=-l_{200}^{D+4}(\overline\sigma),\\
\frac{d}{d\overline\sigma}l_{200}^{D+4}(\overline\sigma)
&=-2l_{300}^{D+6}(\overline\sigma).
\end{aligned}
\label{eqIsoMThresholdDerivatives}
\end{equation}
Consequently, expansion about the spontaneous minimum,
where $\overline\sigma=0$, yields
\begin{equation}
\begin{aligned}
l_{100}^{D+2}(\overline\sigma)
={}&l_{100}^{D+2}(0)
-\overline\sigma\,l_{200}^{D+4}(0)\\
&+\overline\sigma^2\,l_{300}^{D+6}(0)
+O(\overline\sigma^3).
\end{aligned}
\label{eqIsoMThresholdExpansionCheck}
\end{equation}
Inserting this expansion into Eq.~(\ref{eqIsoMStressedThresholdFlow})
gives
\begin{equation}
\begin{aligned}
\left.\partial_t\overline\sigma_k\right|_{\rho}
={}&-2v_Dd_c\overline K_k l_{100}^{D+2}(0)\\
&+\bigl[-(2-\eta_k)
 +2v_Dd_c\overline K_k l_{200}^{D+4}(0)\bigr]
 \overline\sigma_k\\
&-2v_Dd_c\overline K_k l_{300}^{D+6}(0)
 \overline\sigma_k^2
+O(\overline\sigma_k^3).
\end{aligned}
\label{eqIsoMStressOffMinExpansion}
\end{equation}
Its constant and linear terms coincide with
Eq.~(\ref{eqIsoMStressBetaExplicit}), because the beta functions of
$K_k$ and $\rho_k^{(0)}$ used there are obtained by projecting the
same flexural Wetterich equation at its tensionless running minimum.
The stress dependence of the flexural propagator generates
quadratic and higher-order terms in $\overline\sigma_k$, corresponding
to higher powers of $\rho-\rho_k^{(0)}$ and therefore does not preserve a strictly
quadratic $U_k(\rho)$ away from the local projection. The two projections agree through first order in induced stress
\emph{within the quadratic-potential truncation}; their finite-stress
extensions differ because the potential is not closed under the
functional flow.

The stress flow in Eq.~(\ref{eqIsoMStressBetaExplicit}) is affine: its
inhomogeneous term remains nonzero even at zero instantaneous stress.
Thus the coefficient of the absolute stress in that equation cannot by
itself be identified with a stability eigenvalue about a zero-stress
fixed point. To determine the scaling of a small imposed-extension
perturbation within the same quadratic potential,
we instead calculate the differential stress response to a small change
in $\rho_{\rm ext}$ along the homogeneous equation of state, at
fixed running $K_k$ and $\rho_k^{(0)}$.

Within the quadratic truncation, consider two nearby imposed extensions
separated by a $k$-independent $\delta\rho_{\rm ext}$, sharing the
same running $K_k$ and $\rho_k^{(0)}$.
Subtracting the equation of state~(\ref{eqEOSisoM_RG}), obtained from the homogeneous potential~(\ref{eqUkGeneric}), at the two values gives
\begin{equation}
\delta\sigma_k^{\rm int}=\frac D2 K_k\,\delta\rho_{\rm ext}.
\label{eqIsoMResponseDifference}
\end{equation}
The corresponding dimensionless stress difference is defined by
$\delta\overline\sigma_k^{\rm int}
=\delta\sigma_k^{\rm int}/(Z_k k^2)$.
The common running minimum cancels from this difference. Equivalently,
subtracting the fixed-extension flow~(\ref{eqIsoMStressFlow}) for the two
backgrounds cancels its inhomogeneous term
$-DK_k\partial_t\rho_k^{(0)}/2$, leaving
$\partial_t\delta\sigma_k^{\rm int}
=(\partial_tK_k/K_k)\delta\sigma_k^{\rm int}$.
To express this response in RG variables, note that
$\delta\overline\sigma_k^{\rm int}
=(D/2)\overline K_k\,Z_k k^{2-D}\delta\rho_{\rm ext}$.
Taking its logarithmic derivative, using
$\eta_k=-\partial_t\ln Z_k$, gives
\begin{equation}
\partial_t\delta\overline\sigma_k^{\rm int}
=\left[-(D-2+\eta_k)
+\partial_t\ln\overline K_k\right]
\delta\overline\sigma_k^{\rm int}.
\label{eqIsoMLinear}
\end{equation}
Equation~(\ref{eqIsoMLinear}) describes the RG scaling of the
differential stress response with respect to the imposed extension
along the homogeneous equation of state. At the
flat-phase fixed point
$\overline K_k\to\overline K_{*}\ne0$,
$\partial_t\ln\overline K_k\to0$, so this response scales with
$y_e=D-2+\eta$. 

The same homogeneous scaling can be expressed directly in terms of the
extension control variable. With the physical infrared spontaneous
extension $\rho_{\rm sp}=\lim_{k\to0}\rho_k^{(0)}$ as a fixed reference,
set
\begin{equation}
\Delta\rho=\rho_{\rm ext}-\rho_{\rm sp},\qquad
 \Delta\overline\rho_k=Z_k k^{2-D}\Delta\rho.
\label{eqIsoMScalingField}
\end{equation}
Taking the $t$ derivative of Eq.~(\ref{eqIsoMScalingField}) at
fixed $\rho_{\rm ext}$ and $\rho_{\rm sp}$, and using
Eq.~(\ref{eqeta}), gives the rescaling identity
\begin{equation}
\boxed{\partial_t\Delta\overline\rho_k=-(D-2+\eta_k)\Delta\overline\rho_k.}
\label{eqIsoMScalingFieldBeta}
\end{equation}
At $\Delta\overline\rho_k=0$ and $\eta_k\to\eta$ the rescaling identity has coefficient
$-y_e=-(D-2+\eta)$, for $t=\ln(k/\Lambda)$.
This homogeneous rescaling identifies the candidate mechanical eigenvalue within the retained projection. Appendix~\ref{app:isometric-linearization} gives the affine stress flow and the nonzero-projection condition for its interpretation as the physical isometric exponent.

Assuming that the imposed-extension perturbation $\Delta\rho=\rho_{\rm ext}-\rho_{\rm sp}$ has a nonzero linear projection onto the relevant mechanical RG eigenfield, with eigenvalue $y_e=D-2+\eta$ associated with the homogeneous rescaling in Eq.~(\ref{eqIsoMScalingFieldBeta}), the strain-controlled characteristic length $\xi_e$ behaves as
\begin{equation}
\xi_e
\sim
\left|
\rho_{\rm ext}-\rho_{\rm sp}
\right|^{-\nu_e},
\qquad
\nu_e
=
\frac{1}{D-2+\eta}.
\label{eqNuIsoM}
\end{equation}

Define the deviation of the projected strain from its spontaneous value by
\begin{equation}
\Delta e
\equiv
\frac{D}{2}
\left(
\rho_{\rm ext}-\rho_{\rm sp}
\right).
\label{eqDeltaEDef}
\end{equation}
Assuming hyperscaling for the singular fixed-extension free-energy density, $F_{e,\mathrm{sing}}\sim \xi_e^{-D}$, as used in the isometric scaling analysis of Shankar and Nelson~\cite{shankar21},
Eq.~(\ref{eqNuIsoM}) gives
$F_{e,\mathrm{sing}}\sim|\Delta e|^{D\nu_e}$.
This singular free-energy contribution is the nonanalytic part of $F_e$ after subtracting its regular background. Its derivative yields the \emph{singular contribution to the induced internal stress}, denoted $\Delta\sigma_{\mathrm{sing}}^{\rm int}$. The thermodynamic conjugacy relation~(\ref{eqConjugacy}) then yields
\begin{equation*}
\Delta\sigma_{\mathrm{sing}}^{\rm int}
=\frac{\partial F_{e,\mathrm{sing}}}{\partial e}
\sim\mathrm{sgn}(\Delta e)|\Delta e|^{D\nu_e-1}.
\end{equation*}
The exponent is $D\nu_e-1=(2-\eta)/(D-2+\eta)$.
The total induced stress near the flat-state instability has, in general, an analytic background in addition to the singular contribution~\cite{shankar21},
\begin{equation}
\Delta\sigma^{\rm int}
=
c_1\Delta e
+
c_s\,\mathrm{sgn}(\Delta e)
|\Delta e|^\theta
+\cdots,
\label{eqIsoMTotalStress}
\end{equation}
where $c_1$ and $c_s$ are nonuniversal amplitudes. The critical scaling field is therefore the singular part
\begin{equation}
|\Delta\sigma_{\rm sing}^{\rm int}|
\sim
|\Delta e|^\theta,
\qquad
\theta
=
\frac{2-\eta}{D-2+\eta},
\label{eqIsoMHooke}
\end{equation}
in agreement with Eq.~(\ref{eqThetaExponent}). 
For $\theta>1$, the regular coefficient $c_1$ controls the leading linear response when it is finite, whereas $c_s$ characterizes the singular contribution. In the homogeneous NPRG projection, $\delta\sigma_k^{\rm int}=K_k\,\delta e$ and $K_k\sim k^{\eta_u}$, where $\eta_u=4-D-2\eta$. At the strain-controlled matching scale $k\sim\xi_e^{-1}\sim|\Delta e|^{\nu_e}$, this gives

\begin{equation*}
\begin{aligned}
\Delta\sigma_{\rm sing}^{\rm int}
&\sim K_{k\sim\xi_e^{-1}}\Delta e\\
&\sim\operatorname{sgn}(\Delta e)|\Delta e|^{1+\eta_u\nu_e},
\end{aligned}
\end{equation*}
with $1+\eta_u\nu_e=\theta$. This matching reproduces the singular equation of state. The coefficient $c_1$ in the total fixed-frame response represents any additional analytic stiffness associated with the mechanical boundary conditions; the homogeneous critical sector determines the singular scaling.

The stress- and strain-controlled characteristic-length exponents satisfy
\begin{equation}
\nu_\sigma
=
\frac{\nu_e}{\theta}
=
\frac{1}{2-\eta},
\qquad
\nu_e=\theta\nu_\sigma.
\label{eqThermoReparamRelation}
\end{equation}
Using the singular equation of state, the characteristic length $\xi_e$ can also be expressed in terms of the singular part of the induced internal stress as
\begin{equation}
\xi_e
\sim
|\Delta\sigma_{\rm sing}^{\rm int}|^{-\nu_\sigma},
\qquad \nu_\sigma=\frac{\nu_e}{\theta}.
\label{eqIsoMSameStressNu}
\end{equation}
Here $\Delta\sigma_{\rm sing}^{\rm int}$ is the singular contribution defined in Eq.~(\ref{eqIsoMTotalStress}). The relation $\nu_e=\theta\nu_\sigma$ follows from the singular equation of state in the homogeneous-sector NPRG.

\subsection{Finite-size interpretation and crossover scales}
\label{secFiniteSizeCrossover}

The relevant perturbations identified above also admit a useful
finite-size interpretation. We introduce the Ginzburg scale
$k_G=L_G^{-1}$, which separates two regimes of the RG flow~\cite{aronovitz88,ledoussal92,gazit09,kownacki09,los09}.
For $k\gg k_G$, the membrane is in the short-wavelength regime,
where anomalous elasticity has not yet developed. For $k\ll k_G$,
the dimensionless elastic couplings approach the flat-phase fixed point
$\mathbf{P}_4$, and the bending rigidity exhibits anomalous scaling.
In this regime, one has
\begin{equation}
Z_k
\simeq
Z_{k_G}
\left(
\frac{k}{k_G}
\right)^{-\eta},
\qquad
k\ll k_G.
\label{eqZGinzburgScaling}
\end{equation}
The Ginzburg length $L_G$ is nonuniversal and characterizes the
crossover between these two regimes. A harmonic-flow estimate can be
used to attach a microscopic value to $L_G$, but its numerical
prefactor depends on the normalization of the elastic couplings and
on the regulator; only the separation of the two scaling regimes is
needed here.

The stress-controlled crossover length of Eq.~(\ref{eqNuIsoT}) can be expressed using $L_G$ and $\kappa_G$. The balance $|\sigma^{\rm ext}|\sim Z(q)q^2$, with $q=\xi_\sigma^{-1}$ and $Z(q)\simeq\kappa_G(qL_G)^{-\eta}$ in the anomalous regime, gives
\begin{equation}
\xi_\sigma
\sim
L_G
\left[
\frac{\kappa_G}
{|\sigma^{\rm ext}|L_G^2}
\right]^{\frac{1}{2-\eta}},
\qquad
\xi_\sigma\gg L_G.
\label{eqLsigmaAnomalous}
\end{equation}
Here $\kappa_G$ denotes the effective bending rigidity at the Ginzburg scale.

If $\xi_\sigma\lesssim L_G$, the wavevector $q\sim1/\xi_\sigma$ lies above $k_G$, so that $Z(q)\simeq\kappa_G$ rather than the power law (\ref{eqZGinzburgScaling}). The same balance $|\sigma^{\rm ext}|\sim Z(q)q^2$ then yields the harmonic estimate
\begin{equation}
\xi_\sigma
\sim
\left(
\frac{\kappa_G}{|\sigma^{\rm ext}|}
\right)^{1/2},
\qquad
\xi_\sigma\lesssim L_G.
\label{eqLsigmaHarmonic}
\end{equation}
The crossover between Eqs.~(\ref{eqLsigmaAnomalous}) and
(\ref{eqLsigmaHarmonic}) occurs for a stress of order
\begin{equation}
\sigma_G
\sim
\frac{\kappa_G}{L_G^2},
\label{eqSigmaG}
\end{equation}
up to a nonuniversal numerical factor.

For a membrane of linear size $L$, the infrared flow stops at $k\sim L^{-1}$. Under compression, the matching condition $\xi_\sigma\sim L$ predicts $|\sigma_{\rm buck}(L)|\sim L^{-(2-\eta)}$ for $L\gg L_G$. Equivalently, the inverse flexural vertex of Eq.~(\ref{eqTransverseTwoPointVertexStress}) vanishes at the lowest accessible mode $q_{\min}\sim L^{-1}$ when $Z(q_{\min})q_{\min}^2=|\sigma_{\rm buck}(L)|$. Writing $Z(q_{\min})\sim Z_{1/L}$ gives
\begin{equation}
Z_{1/L}q_{\min}^4
-
|\sigma_{\rm buck}(L)|q_{\min}^2
\simeq
0.
\label{eqFiniteSizeStabilityCondition}
\end{equation}
Thus
$|\sigma_{\rm buck}(L)|\sim Z_{1/L}L^{-2}$.
Using the anomalous scaling of $Z_k$, one obtains, for $L\gg L_G$,
\begin{equation}
\boxed{
|\sigma_{\rm buck}(L)|
\sim
\frac{\kappa_G}{L^2}
\left(
\frac{L}{L_G}
\right)^{\eta}
},
\qquad
L\gg L_G,
\label{eqFiniteSizeBucklingStress}
\end{equation}
whereas in the harmonic regime one recovers
\begin{equation}
|\sigma_{\rm buck}(L)|
\sim
\frac{\kappa_G}{L^2},
\qquad L\lesssim L_G.
\label{eqFiniteSizeBucklingStressHarmonic}
\end{equation}
Equations~(\ref{eqFiniteSizeBucklingStress}) and (\ref{eqFiniteSizeBucklingStressHarmonic}) give the linear stability threshold of the flat solution. For a fixed-extension protocol, the corresponding singular stress scale follows by combining $\xi_e\sim L$ with the singular equation of state; a regular mechanical reaction stress can be added according to Eq.~(\ref{eqIsoMTotalStress}). The replacement of the bare bending rigidity by its
scale-dependent value at the unstable wavelength is also the physical
mechanism underlying the thermally enhanced finite-size buckling thresholds
found in recent analyses of thermalized sheets~\cite{morshedifard21,shankar21}.

On the tensile side, $\xi_\sigma$ instead marks the crossover beyond
which the positive $q^2$ term suppresses long-wavelength flexural
fluctuations and the membrane progressively enters the
tension-dominated regime discussed in Sec.~\ref{SecOS}. Thus the same
RG crossover scale has different physical consequences on the two
sides of zero stress:
\begin{equation}
\begin{aligned}
\sigma^{\rm ext}>0,\quad L\gtrsim \xi_\sigma
&:\quad \text{tension-dominated flat regime},\\
\sigma^{\rm ext}<0,\quad L\gtrsim \xi_\sigma
&:\quad \text{flat-state instability}.
\end{aligned}
\label{eqStressRegimeSummary}
\end{equation}

For the isometric protocol, the strain-controlled length of Eq.~(\ref{eqNuIsoM}) enters the finite-size criterion through
\begin{equation}
\xi_e
\sim
\left|
\rho_{\rm ext}-\rho_{\rm sp}
\right|^{-\nu_e},
\qquad
\nu_e
=
\frac{1}{D-2+\eta}.
\label{eqLeFiniteSize}
\end{equation}
The condition $\xi_e\sim L$ gives $|\Delta e|\sim L^{-1/\nu_e}$ for the extension-controlled threshold. Through the singular equation of state, it implies $|\Delta\sigma_{\rm sing}^{\rm int}|\sim L^{-\theta/\nu_e}=L^{-1/\nu_\sigma}=L^{-(2-\eta)}$, reproducing the stress-controlled exponent in Eq.~(\ref{eqFiniteSizeBucklingStress}). The full reaction stress follows the regular-plus-singular decomposition in Eq.~(\ref{eqIsoMTotalStress}).

\begin{figure*}[t]
\centering
\includegraphics[width=\textwidth]{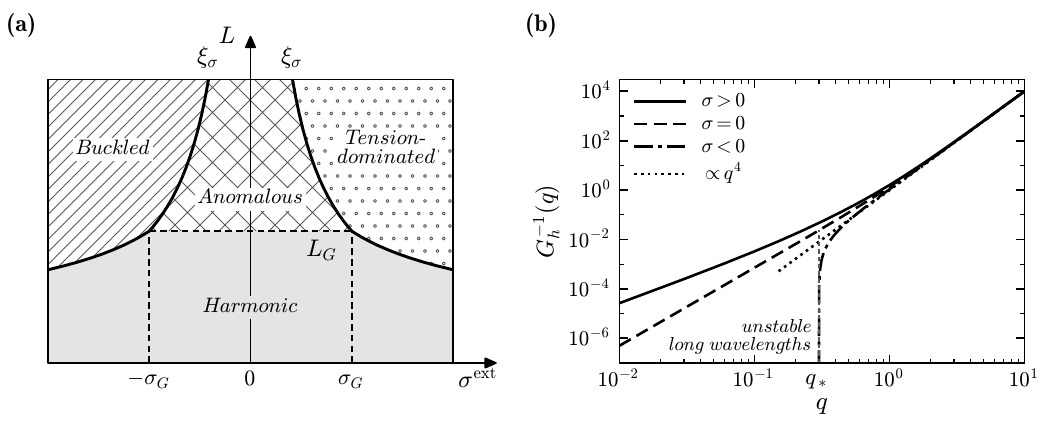}
\caption{Schematic finite-size interpretation of an isotropic mechanical constraint at a fixed temperature well inside the flat phase. (a) The Ginzburg length $L_G$ separates the harmonic and anomalous flat regimes at weak stress. The solid curves denote the stress-induced scale $L=\xi_\sigma$, and their intersections with $L=L_G$ define the crossover stresses $\pm\sigma_G$. For $\sigma^{\rm ext}<0$, crossing this curve corresponds to loss of stability of the homogeneous flat state; for $\sigma^{\rm ext}>0$, it marks a crossover to a tension-dominated flat regime rather than a symmetric phase transition. For $\xi_\sigma\lesssim L_G$, $\xi_\sigma\sim |\sigma^{\rm ext}|^{-1/2}$, whereas for $\xi_\sigma\gg L_G$, $\xi_\sigma\sim |\sigma^{\rm ext}|^{-1/(2-\eta)}$. (b) Corresponding schematic flexural inverse vertex $G_h^{-1}(q)=Z(q)q^4+\sigma q^2$, with $Z(q)\propto q^{-\eta}$ below $k_G$ (dotted line: bare $q^4$ law). Positive tension stabilizes and screens long-wavelength flexural modes, while under compression ($\sigma<0$) the characteristic wavevector $q_*=\sqrt{|\sigma|/Z(q_*)}$ is defined by $G_h^{-1}(q_*)=0$. The interval $0<q<q_*$ corresponds to unstable long-wavelength modes with $G_h^{-1}(q)<0$; the logarithmic plot represents only the positive branch for $q>q_*$. At the finite-size buckling threshold, $q_*$ reaches the lowest accessible wavevector $q_{\min}$, as expressed in Eq.~(\ref{eqFiniteSizeStabilityCondition}), with the renormalized bending rigidity evaluated at $q_{\min}$. The figure is schematic and not to scale.}
\label{figFiniteSizeRegimes}
\end{figure*}

For weak enough stress such that $\xi_\sigma\gg L_G$, the resulting
sequence of scales can be summarized schematically as
\begin{equation}
\begin{array}{lll}
L\ll L_G
&:& \text{harmonic flat regime},\\
L_G\ll L\ll \xi_\sigma
&:& \text{anomalous flat regime},\\
L\gtrsim \xi_\sigma,\ \sigma^{\rm ext}>0
&:& \text{tension-dominated crossover},\\
L\gtrsim \xi_\sigma,\ \sigma^{\rm ext}<0
&:& \text{flat-state buckling instability}.
\end{array}
\label{eqFiniteSizeRegimeMap}
\end{equation}
The resulting hierarchy of regimes and the corresponding change of the
flexural quadratic vertex are summarized schematically in
Fig.~\ref{figFiniteSizeRegimes}.

This finite-size interpretation is also useful for the strong-tension crossover discussed below.

\subsection{Comparison with perturbation theory}

We now compare the NPRG description with perturbative formulations. The perturbative RG description of the tensionless flat phase was established at one loop by Aronovitz and Lubensky~\cite{aronovitz88}; the weak-coupling expansion of this flat-phase anomalous elasticity has since been extended to two, three, and four loops~\cite{coquand20a,metayer22,pikelner22,metayer24,metayerteber25}. These higher-order calculations concern the intrinsic anomalous elasticity of the flat phase rather than the buckling problem itself.

Perturbative treatments directly relevant to mechanical stress and buckling developed in parallel along two complementary routes. Aronovitz, Golubovic, and Lubensky~\cite{aronovitz89} studied the flat phase in the presence of an externally imposed stress, corresponding to the isotensional setting, and derived the anomalous stress--strain response together with the rotational Ward identity controlling the long-wavelength flexural propagator. Guitter \emph{et al.}~\cite{guitter89} formulated stretched membranes with constrained boundary conditions, keeping a linear strain (tension) coupling whose renormalization is tied to the choice of flat reference configuration. The comparison with the present NPRG construction therefore has two logically distinct aspects. First, one must understand how the change of flat reference configuration and the associated stress term are represented when the embedding field is decomposed into phonon and flexural modes. Second, one must compare the scaling fields and the thermodynamic constraints used in the two ensembles.

To avoid ambiguities between notational conventions, we translate the anomalous exponents of these earlier works into the notation used throughout the present paper. The flexural exponent denoted $\eta_h$ by Aronovitz, Golubovic, and Lubensky is our $\eta$. Likewise, the exponent denoted $\eta'$ by Guitter \emph{et al.} in their buckling analysis is the same flat-phase anomalous exponent, while their $\eta'_u$ is our in-plane exponent $\eta_u$:
\begin{equation*}
\eta_h^{\rm AGL}=\eta'_{\rm Guitter}=\eta,
\qquad
\eta_u^{\rm AGL}=\eta'_{u,\rm Guitter}=\eta_u.
\end{equation*}
Accordingly, we write the results of both works below directly in terms of $\eta$ and $\eta_u$. Primed anomalous exponents are retained only when referring explicitly to the later Shankar--Nelson notation, where the primes distinguish their isometric quantities from the isotensional ones.

\subsubsection{Stress-controlled formulation of Aronovitz, Golubovic, and Lubensky}

Aronovitz, Golubovic, and Lubensky~\cite{aronovitz89} introduced the external stress as the field conjugate to the flat-phase order parameter and analyzed the nonlinear response at the anomalous low-temperature fixed point. Using the notation just specified, their result for an isotropic external stress $\sigma$ reads
\begin{equation*}
 e \sim \sigma^{1-\eta_\sigma},
 \qquad
 \eta_\sigma
 =
 \frac{\eta_u}{2-\eta},
\end{equation*}
where $e$ is the isotropic strain. Rotational invariance gives the Ward identity
\begin{equation*}
\eta_u=4-D-2\eta.
\end{equation*}
Inverting the equation of state therefore gives directly, in the notation of the present work,
\begin{equation*}
\sigma
\sim
|e|^{\theta},
\qquad
\theta
=
\frac{1}{1-\eta_\sigma}
=
\frac{2-\eta}{D-2+\eta}.
\end{equation*}
This is precisely the anomalous stress--strain exponent derived in Eq.~(\ref{eqThetaExponent}).

Using $G_h$ for the flexural propagator (the quantity denoted $G_{hh}$ in Ref.~\cite{aronovitz89}), their long-wavelength Ward identity reads
\begin{equation*}
\lim_{q\to0} q^2 G_h(q)=\sigma^{-1}.
\end{equation*}
Combining this relation with the zero-stress flat-phase scaling $G_h(q)\sim q^{-4+\eta}$ identifies the characteristic stress scale through $q_\sigma^{2-\eta}\sim|\sigma|$. On the tensile side, $q_\sigma^{-1}$ is the stress crossover length; approaching the instability from the compressive side, the same scaling gives the buckling/instability length. In the notation of Sec.~III, its exponent is therefore
\begin{equation*}
\nu_\sigma=\frac{1}{2-\eta},
\end{equation*}
the isotensional value obtained above. Thus the Aronovitz--Golubovic--Lubensky calculation provides the stress-controlled counterpart of the strain-controlled perturbative construction discussed next.

\subsubsection{Guitter \emph{et al.} two-field formulation}\label{secGuitterTwoField}

Guitter \emph{et al.}~\cite{guitter89} organize fluctuations around a chosen flat background through
\begin{equation}
\mathbf r
=
\mathbf r_0+\mathbf u+\mathbf h,
\label{eqr0}
\end{equation}
where $\mathbf u$ is the in-plane phonon field and $\mathbf h$ the flexural field. In this parametrization rotational invariance is encoded through Ward identities relating the phonon and flexural sectors.

Following Appendix~B of Guitter \emph{et al.}, whose scaling argument is reconstructed in detail in our Appendix~\ref{app:GDdetails}, the flat Hamiltonian may be written as
\begin{equation}
\mathcal H_{\rm flat}
=
\int d^D x
\left[
\frac12(\partial^2\widetilde{\mathbf h})^2
+
\widehat\mu_0(v_{\alpha\beta})^2
+
\frac{\widehat K_0}{2}v^2
+
\widehat\tau_0\,v
\right],
\label{eqGDHamiltonian}
\end{equation}
where $v=u_{\alpha\alpha}$ and
\begin{equation}
\widehat K_0
=
\widehat\lambda_0+\frac{2}{D}\widehat\mu_0.
\end{equation}

\paragraph{Affine reference shift and renormalization identity.}
Using the affine change of reference in Eqs.~(\ref{eqShiftStrain})--(\ref{eqTensionRedef}), the linear strain term is absorbed, for $\widehat K_0\neq0$, by
\begin{equation}
\widetilde u'_\alpha(\mathbf x)
=
\widetilde u_\alpha(\mathbf x)
+
x^\alpha
\frac{\widehat\tau_0}
{D\widehat K_0},
\label{eqGDAffineShift}
\end{equation}
which changes the Hamiltonian only by a field-independent constant. This is the perturbative realization of the same homogeneous volume--tension reparametrization discussed in Sec.~II. As emphasized by Guitter \emph{et al.}, the affine shift is tied to the boundary conditions: a global dilation that removes the tension parameter changes the boundary condition on the in-plane field. Equation~(\ref{eqGDAffineShift}) therefore acts as a reparametrization relating descriptions with different homogeneous reference data and provides the origin of the associated renormalization identity; at fixed clamped boundary conditions the corresponding change of boundary data must be tracked explicitly.

The comparison with the NPRG is particularly transparent at this point. In the perturbative decomposition, the homogeneous extension is absorbed into the chosen background $\mathbf r_0$. Consequently, changing the preferred flat extension is represented by the affine transformation~(\ref{eqGDAffineShift}) and by the renormalization of the linear strain coefficient. In the embedding-field NPRG, by contrast, the running spontaneous squared extension $\rho_k^{(0)}$ is kept explicitly in the strain tensor. On a homogeneous background of squared extension $\rho$, the same geometrical mismatch is already encoded in
\begin{equation}
\tau_k(\rho)
=
\frac{D}{2}K_k\bigl(\rho-\rho_k^{(0)}\bigr).
\label{eqNPRGExplicitReparamComparison}
\end{equation}
A change of reference extension therefore changes the explicit mismatch $\rho-\rho_k^{(0)}$ rather than requiring the introduction of an independently renormalized linear strain operator. In this sense, the NPRG realizes nonperturbatively and directly the reparametrization that the perturbative two-field formulation reconstructs through an affine phonon shift.

At the renormalized level the affine reparametrization constrains the renormalization factors. Here $M$ is the renormalization scale and $\varepsilon=4-D$; consistently with the convention used throughout the article, the dimensionless renormalized shear and compression moduli are denoted by $\overline\mu_R$ and $\overline K_R$, while $Z$, $Z_K$, and $Z_\tau$ are respectively the field, compression-modulus, and linear-tension renormalization factors. We also use $\beta_\mu=M\,\partial_M\overline\mu_R|_0$, $\beta_K=M\,\partial_M\overline K_R|_0$, $\gamma=M\,\partial_M\ln Z|_0$, and $\gamma_\tau=M\,\partial_M\ln\widehat\tau_R|_0$, with derivatives taken at fixed bare parameters; $\widehat\tau_R$ is the renormalized tension-like scaling field. Writing the finite coefficient of the affine shift as
\begin{equation}
a_{\rm aff}(\overline\mu_R,\overline K_R)
=
\frac{1}{D\overline K_R}
\frac{Z_\tau}{M^\varepsilon Z_K},
\label{eqGDa}
\end{equation}
one obtains
\begin{equation}
\gamma_\tau+\gamma-\varepsilon
=
-\beta_\mu\partial_{\overline\mu_R}\ln a_{\rm aff}
-\beta_K\partial_{\overline K_R}\ln a_{\rm aff}.
\label{eqGDWardRG}
\end{equation}
At a compressible fixed point with $\overline K_R^*\neq0$, regularity of $a_{\rm aff}$ therefore gives the nontrivial identity
\begin{equation}
\boxed{
\gamma_\tau^*+\gamma^*
=
\varepsilon
}.
\label{eqGDgammaRelation}
\end{equation}
The derivation of Eq.~(\ref{eqGDgammaRelation}) follows from combining multiplicative renormalization with the exact affine change of flat reference configuration and is one of the delicate steps of the perturbative construction. We give the complete derivation in Appendix~\ref{app:GDdetails}, Sec.~\ref{app:GDaffineShift}.

Equation~(\ref{eqGDgammaRelation}) is the affine-shift renormalization identity of the compressible flat theory. Finiteness of the renormalized affine reparametrization fixes $\gamma_\tau$ at a fixed point in terms of the field anomalous dimension and the canonical factor $\varepsilon=4-D$. This identity supplies the extra relation needed to eliminate $\gamma_\tau^*$ from the scaling laws. The physical equation of state follows after combining it with the rotational Ward identity introduced below.

\paragraph{Comparison of the tension RG flows.}\label{secGuitterFlowComparison}
A more direct comparison with the fixed-extension NPRG is obtained by considering the RG flow of the tension-like perturbation itself. In the dimensional-regularization and minimal-subtraction framework of Guitter \emph{et al.}~\cite{guitter89}, the renormalized linear-strain coupling is defined multiplicatively by $\widehat\tau_R=ZZ_\tau^{-1}\widehat\tau_0$ [their Eq.~(B13)]. With $\widetilde\tau_R=\widehat\tau_R/M^2$ and the Wilson function $\gamma_\tau=M\partial_M\ln\widehat\tau_R|_0$, this implies
\begin{equation}
M\left.\frac{\partial\widetilde\tau_R}{\partial M}\right|_0
=-(2-\gamma_\tau)\widetilde\tau_R.
\label{eqGDLinearTensionBetaComparison}
\end{equation}
At a compressible flat-phase fixed point, Eq.~(\ref{eqGDgammaRelation}) and $\gamma^*=\eta$ give $2-\gamma_\tau^*=D-2+\eta$. Thus the scaling eigenvalue of this perturbation is $y_e=D-2+\eta$. The corresponding coefficient can be recovered directly from our explicit dimensionless induced-stress flow, Eq.~(\ref{eqIsoMStressBetaExplicit}). Indeed, for $\overline K_*\neq0$, the fixed-point condition in Eq.~(\ref{eqIsoMKBeta}) yields
\begin{equation}
2v_Dd_c\overline K_*l_{200}^{D+4}(0)=4-D-2\eta.
\end{equation}
Consequently, the coefficient multiplying $\overline\sigma_k^{\rm int}$ in Eq.~(\ref{eqIsoMStressBetaExplicit}) reduces to
\begin{equation}
-(2-\eta)+2v_Dd_c\overline K_*l_{200}^{D+4}(0)
=-(D-2+\eta).
\label{eqNPRGGuitterStressCoefficient}
\end{equation}
This agreement concerns the linear scaling coefficient at the flat-phase fixed point, not an identity between the complete beta functions. In particular, our fixed-frame stress flow contains the nonvanishing inhomogeneous contribution $-2v_Dd_c\overline K_k l_{100}^{D+2}(0)$, which tracks the displacement of the spontaneous minimum $\rho_k^{(0)}$ while the physical imposed extension $\rho_{\rm ext}$ is held fixed. By contrast, the multiplicative definition of $\widetilde\tau_R$ makes its zero-coupling surface invariant in the perturbative scheme. This difference reflects the choice of running reference configuration and renormalization prescription; it does not imply distinct universal scaling dimensions.

The closer counterpart of Guitter \emph{et al.}'s homogeneous flow is therefore the \emph{differential} response of our stress to an infinitesimal fixed extension difference, calculated along the same homogeneous equation of state. As shown in Eq.~(\ref{eqIsoMLinear}),
\begin{equation}
\partial_t\delta\overline\sigma_k^{\rm int}
=\left[-(D-2+\eta_k)+\partial_t\ln\overline K_k\right]
\delta\overline\sigma_k^{\rm int},
\end{equation}
which becomes $\partial_t\delta\overline\sigma_k^{\rm int}=-(D-2+\eta)\delta\overline\sigma_k^{\rm int}$ at the flat fixed point. The cancellation of the moving-minimum term relies on comparing two imposed extensions using the same running reference potential; it does not, by itself, establish the full operator spectrum of a separately renormalized constrained theory. The two approaches thus give the same strain-controlled scaling exponent, $\nu_e=1/(D-2+\eta)$, while organizing the absolute tension and the reference extension differently.

\paragraph{Equation of state and exponent $\theta$.}
We now derive the physical equation of state and determine the exponent $\theta$ in the perturbative formulation of Guitter \emph{et al.} The derivation combines the RG scaling of the flexural two-point vertex with a rotational Ward identity. In their notation, $\Gamma^{(2,0)}(p^2,\widehat\tau_R)$ denotes the one-particle-irreducible two-point vertex with two flexural legs and no phonon legs, evaluated about the homogeneous flat reference configuration. It is the inverse flexural propagator. Solving the homogeneous RG equation for this vertex at the flat-phase fixed point gives
\begin{equation}
\Gamma^{(2,0)}
(p^2,\widehat\tau_R)
=
\widehat\tau_R^{
\frac{4-\gamma^*}{2-\gamma_\tau^*}
}
g\left(
p^2
\widehat\tau_R^{
-\frac{2}{2-\gamma_\tau^*}
}
\right).
\label{eqGDB31}
\end{equation}
This result follows specifically from the Callan--Symanzik equation evaluated at the flat-phase fixed point. Its derivation is given in Appendix~\ref{app:GDdetails}, Secs.~\ref{app:GDCS}--\ref{app:GDhomogeneousScaling}. It identifies the infrared length scale as
\begin{equation}
\xi
\sim
\widehat\tau_R^{
-\frac{1}{2-\gamma_\tau^*}
}.
\label{eqGDXi}
\end{equation}
Using Eq.~(\ref{eqGDgammaRelation}) and translating Guitter \emph{et al.}'s primed anomalous exponent into our notation, $\eta=\gamma^*$ at the fixed point, gives
\begin{equation}
2-\gamma_\tau^*
=
D-2+\eta,
\end{equation}
and hence
\begin{equation}
\nu_e
=
\frac{1}{D-2+\eta},
\end{equation}
which is the strain-controlled exponent obtained in Sec.~III.

To recover the physical equation of state, the renormalized variable $\widehat\tau_R$ multiplying the linear strain operator must be related to the macroscopic force conjugate to the imposed extension. Rotational invariance supplies this second, conceptually distinct relation. A uniform rotation mixes a long-wavelength flexural tilt with an in-plane strain; invariance under this transformation forces the macroscopic force $f$ to be proportional, up to convention-dependent normalization, to the $p^2$ coefficient of the flexural two-point vertex,
\begin{equation}
f
\propto
\left.
\frac{\partial\Gamma^{(2,0)}(p^2,\widehat\tau_R)}
{\partial p^2}
\right|_{p^2=0}.
\label{eqGDForceWardMain}
\end{equation}
This is the rotational Ward identity; the corresponding stress-controlled identity was derived explicitly by Aronovitz, Golubovic, and Lubensky~\cite{aronovitz89}, and Guitter \emph{et al.} use the same rotational structure in their buckling analysis~\cite{guitter89}. Applying it to Eq.~(\ref{eqGDB31}) yields
\begin{equation}
f
\sim
\widehat\tau_R^{
\frac{2-\eta}{D-2+\eta}
}.
\label{eqGDForceTauMain}
\end{equation}
The same homogeneous RG analysis gives
\begin{equation}
\zeta-1
\sim
\widehat\tau_R^{
\frac{D-2+\eta}{2-\gamma_\tau^*}
}
\sim
\widehat\tau_R,
\label{eqGDExtensionTauMain}
\end{equation}
where the second equality uses Eq.~(\ref{eqGDgammaRelation}). Eliminating $\widehat\tau_R$ between Eqs.~(\ref{eqGDForceTauMain}) and (\ref{eqGDExtensionTauMain}) finally gives
\begin{equation}
f
\sim
|\zeta-1|^\theta,
\qquad
\theta
=
\frac{2-\eta}{D-2+\eta}.
\label{eqGDPhysicalEOSMain}
\end{equation}
Near the flat reference state, $\rho-\rho_{\rm sp}$ differs from $\zeta-\zeta_{\rm sp}$ only by a finite factor. Equation~(\ref{eqGDPhysicalEOSMain}) therefore reproduces precisely the NPRG equation of state Eq.~(\ref{eqThetaExponent}) and the stress-controlled anomalous Hooke law derived by Aronovitz, Golubovic, and Lubensky~\cite{aronovitz89}. The Ward identity converts the auxiliary perturbative scaling field into the physical force and closes the comparison with the nonperturbative result. The full chain of arguments is reconstructed in Appendix~\ref{app:GDdetails}.

\subsubsection{Flexural-only formulation and the constrained homogeneous mode}\label{sec:SNcomparison}

A different perturbative organization is obtained after integrating out the in-plane phonons. The resulting flexural theory is nonlocal~\cite{shankar21}. In the stress-controlled ensemble this procedure leads to the standard nonlocal quartic interaction between flexural modes. In the fixed-extension ensemble, the homogeneous dilation mode is constrained. Eliminating that mode leaves an additional contribution proportional to
\begin{equation}
\frac{K}{8V_D}
\left[
\int d^Dx\,
(\partial_\alpha\mathbf h)^2
\right]^2,
\label{eqSNGlobalTerm}
\end{equation}
where $V_D$ denotes the $D$-dimensional internal volume of the membrane (its area when $D=2$), and $K$ is the bulk modulus of Eq.~(\ref{eqStability}), denoted $B$ in Ref.~\cite{shankar21}. This is the global quartic term emphasized by Shankar and Nelson~\cite{shankar21}. It arises because the imposed boundary displacement prevents the homogeneous in-plane dilation from relaxing the excess metric length generated by flexural slopes; it does not mean that the spatially averaged local metric has itself been fixed. Their reduced flexural theory represents this constraint by an additional coupling $v$ (unrelated to the trace $v=u_{\alpha\alpha}$ of Sec.~\ref{secGuitterTwoField}): $v=0$ in the isotensional theory, whereas the isometric theory starts with $v=K>0$. Their RG calculation then finds an isotensional fixed point on the invariant subspace $v=0$ and a constrained fixed point at $v\neq0$~\cite{shankar21}.

The underlying thermodynamic conjugacy between fixed stress and fixed strain remains explicit in their construction: the two partition functions are related by the integral transform conjugating strain and stress~\cite{shankar21}. What changes after the homogeneous in-plane mode has been integrated out is the representation of the constraint. In the fixed-extension theory it survives as the nonadditive global interaction in Eq.~(\ref{eqSNGlobalTerm}), and hence as the additional coupling $v$, whereas the fixed-stress theory lies on the invariant subspace $v=0$. Thus the homogeneous volume--tension reparametrization that is explicit in embedding-field variables is represented in the reduced flexural theory by distinct sectors of coupling space. Shankar and Nelson interpret the resulting flows as an ensemble-dependent two-fixed-point structure and relate the corresponding scaling laws through a mechanical analogue of Fisher renormalization~\cite{shankar21}.

In the present embedding-field parametrization, the homogeneous extension remains explicit through $\rho_{\rm ext}$, the running spontaneous minimum $\rho_k^{(0)}$, and the induced mechanical response. The constrained mechanics is therefore organized directly through these variables, while the reduced flexural formulation represents the eliminated homogeneous mode by the global coupling in Eq.~(\ref{eqSNGlobalTerm}). Within the homogeneous-sector embedding-field NPRG, the stress-controlled and strain-controlled exponent values and their conversion relation are recovered from the single flat-phase fixed point $\mathbf{P}_4$. The additional global constrained operator of the flexural-only description has its own RG coupling and stability eigenvalues. Those eigenvalues are independent questions for the enlarged constrained theory space, while the homogeneous embedding-field calculation establishes the thermodynamic exponent conversion.

The critical exponents quoted in the two natural ensembles are linked by the same anomalous exponent $\eta$ and the equation-of-state exponent $\theta$. Shankar and Nelson express both $\nu$ and $\nu'$ in these terms, and their strain-controlled result $\nu'=1/(D-2+\eta)$ coincides with the earlier Guitter \emph{et al.} result. The two-fixed-point structure of their reduced RG representation and the numerical pair $(\nu,\nu')$ are therefore logically distinct pieces of information.

Independently of that fixed-point question, the scaling relations reported by Shankar and Nelson can be compared directly with the earlier perturbative and present NPRG results. They define
\begin{equation}
\xi
\sim
|\Delta\sigma|^{-\nu}
\qquad\text{(isotensional)},
\end{equation}
and
\begin{equation}
\xi
\sim
|\Delta e|^{-\nu'}
\qquad\text{(isometric)}.
\end{equation}
For the isotensional ensemble their nonrenormalization argument gives
\begin{equation}
\nu
=
\frac{1}{2-\eta},
\label{eqSNnu}
\end{equation}
while their anomalous stress--strain exponent satisfies
\begin{equation}
\theta
=
\frac{1}{D\nu-1}
=
\frac{2-\eta}{D-2+\eta}.
\label{eqSNtheta}
\end{equation}
Their Eq.~(8.23b) further relates the two correlation-length exponents as
\begin{equation}
\nu'=\theta\nu.
\label{eqSNExponentRelation}
\end{equation}
Ref.~\cite{shankar21} discusses this set of transformations in analogy with Fisher renormalization; here we only need the explicit scaling relation~(\ref{eqSNExponentRelation}). Combining Eqs.~(\ref{eqSNnu})--(\ref{eqSNExponentRelation}) gives
\begin{equation}
\boxed{
\nu'
=
\frac{1}{D-2+\eta}
},
\label{eqSNGuitterNu}
\end{equation}
which is exactly the strain-controlled correlation-length exponent obtained earlier by Guitter \emph{et al.} and independently recovered in the present NPRG approach. In the notation of the present work, the $\theta$ appearing here is precisely the anomalous stress--strain exponent of Eq.~(\ref{eqThetaExponent}), and Eq.~(\ref{eqSNExponentRelation}) is the same thermodynamic conversion as Eq.~(\ref{eqThermoReparamRelation}).

The content of this relation follows directly from the equation of state:
\begin{equation}
|\Delta\sigma_{\rm sing}|
\sim
|\Delta e|^\theta.
\end{equation}
Hence
\begin{equation}
\xi
\sim
|\Delta e|^{-\nu'}
=
|\Delta\sigma_{\rm sing}|^{-\nu'/\theta}
=
|\Delta\sigma_{\rm sing}|^{-\nu}.
\label{eqSNSameVariable}
\end{equation}
Thus $\nu$ and $\nu'$ are linked by the same anomalous exponent $\eta$ and the stress--strain conversion. Their numerical difference in the natural variables of the two ensembles follows directly from this change of thermodynamic coordinate. When the same thermodynamic scaling field is used, Eq.~(\ref{eqSNSameVariable}) gives the same correlation-length exponent.

\subsubsection{Implications for recent numerical simulations}

Recent atomistic simulations by Granato \emph{et al.} provide useful tests of the scaling laws, but it is essential to distinguish the quantities measured numerically from the theoretical values to which they are compared. In Ref.~\cite{granato25}, with clamped boundaries and fixed compressive strain, the transition is crossed by varying temperature; finite-size scaling gives the numerical estimates
\begin{equation}
\nu_{\rm num}^{(e)}=1.26(5),
\qquad
\gamma_{\rm num}^{(e)}=1.76(9),
\end{equation}
whereas the isometric RG benchmarks quoted in that work are
\begin{equation}
\nu_{\rm th}^{(e)}=1.218,
\qquad
\gamma_{\rm th}^{(e)}=1.436,
\end{equation}
for the value of $\eta$ used in the comparison~\cite{shankar21,granato25}. Because the imposed strain is held fixed, the reduced temperature used in that simulation is a local coordinate transverse to the isometric critical line (provided the line is crossed non-tangentially) and is interpreted with the corresponding strain-controlled RG eigenvalue. In Ref.~\cite{granato26}, which uses a stress-controlled protocol and crosses the transition by varying the external pressure at fixed temperature, the reported numerical values are
\begin{equation}
\begin{aligned}
\nu_{\rm num}^{(\sigma)}&=0.80(5),
&\gamma_{\rm num}^{(\sigma)}&=1.12(3),\\
\nu_{\rm num,der}^{(\sigma)}&=0.81(5)
&&\text{(cumulant derivative)},
\end{aligned}
\end{equation}
while the quoted isotensional RG values are
\begin{equation}
\nu_{\rm th}^{(\sigma)}=0.848,
\qquad
\gamma_{\rm th}^{(\sigma)}=1.
\end{equation}
These theoretical values are quoted in Refs.~\cite{shankar21,granato26}. The agreement of the correlation-length estimates with the corresponding theoretical numbers is reasonable, but the comparison is not uniformly quantitative: the susceptibility exponent differs appreciably in both studies, particularly in the strain-controlled case. The authors themselves discuss finite-size corrections as a possible source of these discrepancies~\cite{granato25,granato26}.

The more recent work goes further and interprets the difference between the two numerical exponent sets as demonstrating two distinct \emph{static} universality classes~\cite{granato26}. That inference is stronger than what this comparison alone establishes. The two correlation-length exponents being compared are associated with different thermodynamic coordinates. In the notation of Shankar and Nelson,
\begin{equation}
\begin{aligned}
\nu&=\frac{1}{2-\eta},
&\nu'&=\theta\nu=\frac{1}{D-2+\eta},\\
\theta&=\frac{2-\eta}{D-2+\eta}.&&
\end{aligned}
\label{eqSNNumericalConversion}
\end{equation}
For the theoretical values quoted in Eq.~(\ref{eqSNNumericalConversion}), the conversion factor is therefore
\begin{equation}
\theta=\frac{\nu'}{\nu}\simeq\frac{1.218}{0.848}\simeq1.44.
\label{eqSNThetaNumerical}
\end{equation}
This is the same quantity as the exponent $\theta$ introduced in Eq.~(\ref{eqThetaExponent}). With the NPRG estimate $\eta\simeq0.85$ used in the present calculation one instead finds $\theta\simeq1.35$; the small numerical difference simply reflects the different estimates of $\eta$ entering the two sets of benchmark numbers. Thus the difference between $\nu\simeq0.848$ and $\nu'\simeq1.218$ is already required by the singular stress--strain equation of state when the same divergent length is parametrized by stress in one case and by strain in the other. A distinction between local universality classes can be tested using further universal information, such as anomalous dimensions and constrained-operator eigenvalues, alongside the natural-variable exponents.

This conclusion is independent of numerical precision. A hypothetical simulation reproducing $0.848$ and $1.218$ exactly in the two natural protocols would test the predicted thermodynamic conversion between the two exponents. Discriminating between the two-fixed-point scenario of the reduced Shankar--Nelson approach and a description based on a single underlying flat-phase fixed point requires additional universal observables. The same pair follows from the earlier Guitter \emph{et al.} strain-controlled result combined with the standard stress-controlled exponent, and it follows in the present NPRG from the single flat-phase fixed point $\mathbf{P}_4$ together with the thermodynamic reparametrization
\begin{equation}
\nu_e
=
\theta\nu_\sigma.
\end{equation}
Thus agreement with the pair of natural-variable exponents checks the scaling laws, while determining the number of fixed points associated with the constrained homogeneous mode requires additional analysis.

A more discriminating numerical test would use the \emph{same thermodynamic scaling field} in both protocols. In a clamped calculation one could measure the total induced internal stress together with the correlation length, but one should first remove the regular Hookean background identified in Eq.~(\ref{eqIsoMTotalStress}), or otherwise isolate the nonlinear singular field $\Delta\sigma_{\rm sing}^{\rm int}$. Replotting $\xi$ directly against the total stress can be dominated by the analytic linear term and need not reveal the critical exponent. A plot of $\xi$ versus $|\Delta\sigma_{\rm sing}^{\rm int}|$ should instead recover the stress exponent $1/(2-\eta)$. Conversely, in a stress-controlled calculation one could use the measured singular strain response and recover the exponent $1/(D-2+\eta)$. Such a cross-parametrized analysis, supplemented by genuinely local universal information such as anomalous dimensions or an operator spectrum, would be required to distinguish a genuinely new local fixed point from a change of thermodynamic coordinates. The closely related roughness and dynamical exponents found in the two simulations~\cite{granato25,granato26} are compatible with common local flat-phase scaling, although they do not by themselves settle the status of the global constrained operator in a flexural-only reduction.

\section{Strong-tension regime and the tension-dominated crossover}
\label{SecOS}

\subsection{Isotensional strong-tension asymptotics}

Throughout this subsection we specialize to the physical membrane,
$D=2$ and $d_c=1$, and work in the isotensional ensemble. The external stress is therefore fixed throughout the RG
flow,
\begin{equation}
\tau_k=\sigma^{\rm ext},
\qquad
\partial_t\sigma^{\rm ext}=0.
\label{eqStrongIsoTCondition}
\end{equation}
For positive stress, the finite-size discussion of
Sec.~\ref{secFiniteSizeCrossover} identifies the scale
$\xi_\sigma=k_\sigma^{-1}$ at which the tensile $q^2$ contribution to
the flexural inverse propagator becomes comparable to the anomalous
$q^4$ contribution. At wavelengths larger than $\xi_\sigma$, the
flexural response is tension dominated.

The corresponding dimensionless stress is
\begin{equation}
\overline{\sigma}^{\rm ext}_k
=
\frac{\sigma^{\rm ext}}{Z_k k^2}.
\label{eqStrongDimensionlessStress}
\end{equation}
Since $\sigma^{\rm ext}$ is an external control parameter, its flow
follows entirely from the rescaling,
\begin{equation}
\partial_t\overline{\sigma}^{\rm ext}_k
=
-(2-\eta_k)\overline{\sigma}^{\rm ext}_k.
\label{eqStrongStressFlow}
\end{equation}
It is convenient to introduce the inverse dimensionless stress
\begin{equation}
\overline{\Sigma}_k
\equiv
\frac{1}{\overline{\sigma}^{\rm ext}_k},
\label{eqStrongSigmaDefinition}
\end{equation}
which obeys
\begin{equation}
\boxed{
\partial_t\overline{\Sigma}_k
=
(2-\eta_k)\overline{\Sigma}_k
}.
\label{eqStrongSigmaFlow}
\end{equation}
Thus, for any fixed positive external stress and $\eta_k<2$,
$\overline{\sigma}^{\rm ext}_k$ grows toward the infrared and
$\overline{\Sigma}_k\to0$. The strong-tension limit considered here
is therefore the infrared asymptotic regime of the stress-controlled
flow. A large value of $\overline{\sigma}^{\rm ext}_k$ does not
necessarily correspond to a large microscopic stress: even a finite
positive $\sigma^{\rm ext}$ becomes large in dimensionless units when
$k$ is sufficiently small.

This behavior is directly visible in the flexural propagator. With
$\overline q=q/k$ and
\begin{equation}
\overline R_k(\overline q)
=
\frac{R_k(k\overline q)}{Z_k k^4},
\end{equation}
we define
\begin{equation}
\overline G_{h,k}(\overline q)
=
Z_k k^4 G_{h,k}(k\overline q).
\end{equation}
In the isotensional ensemble,
\begin{equation}
\overline G_{h,k}(\overline q)
=
\frac{1}{
\overline q^4
+
\overline{\sigma}^{\rm ext}_k\overline q^2
+
\overline R_k(\overline q)
}.
\label{eqStrongPropagator}
\end{equation}
For $\overline{\sigma}^{\rm ext}_k\gg1$,
\begin{equation}
\overline G_{h,k}(\overline q)
\simeq
\overline{\Sigma}_k\,\overline q^{-2},
\label{eqStrongPropagatorAsymptotic}
\end{equation}
over the tension-dominated part of the integration domain. Flexural
fluctuations entering the RG equations are consequently suppressed
as $\overline{\Sigma}_k\to0$.

For the elastic sector we use the dimensionless shear modulus
$\overline\mu_k$ and
\begin{equation}
\overline b_k
=
\frac{
\overline\mu_k
\left(
D\overline\lambda_k+2\overline\mu_k
\right)
}{
\overline\lambda_k+2\overline\mu_k
},
\label{eqStrongBDefinition}
\end{equation}
which is the natural elastic combination appearing after the phonon
modes are integrated out~\cite{ledoussal92}. We first take the infrared flat-phase limit in which the phononic contributions to the projected flows decouple, and then introduce stress into the flexural propagator. For $D=2$, $d_c=1$, and large positive dimensionless stress, the leading expansion at fixed dimensionless elastic couplings yields
\begin{equation}
\begin{aligned}
\partial_t\overline\mu_k
&=
-2\overline\mu_k
+
\frac{3}{2\pi}
\overline\mu_k\overline b_k
\overline\Sigma_k
+
O(\overline\Sigma_k^2),
\\
\partial_t\overline b_k
&=
-2\overline b_k
+
\frac{3}{2\pi}
\overline b_k^2
\overline\Sigma_k
+
O(\overline\Sigma_k^2),
\\
\eta_k
&=
\frac{3}{4\pi}
\overline b_k\overline\Sigma_k
+
O(\overline\Sigma_k^2).
\end{aligned}
\label{eqStrongElasticFlows}
\end{equation}
The remainders denoted $O(\overline\Sigma_k^2)$ in this fixed-coupling expansion are local asymptotic estimates; along a running RG trajectory, the controlling quantities are ratios of elastic couplings to dimensionless stress, as defined next. Logarithmic factors can enter subleading threshold terms. Equation~(\ref{eqStrongSigmaFlow}) completes the RG system in the present ensemble.

The structure of the strong-tension limit is particularly transparent
if the elastic couplings are measured relative to the external stress.
We therefore introduce
\begin{equation}
g_{\mu,k}
=
\overline\mu_k\overline\Sigma_k,
\qquad
g_{b,k}
=
\overline b_k\overline\Sigma_k.
\label{eqStrongRatioDefinitions}
\end{equation}
The leading trajectory expansion is controlled by $g_{\mu,k}\ll1$ and $g_{b,k}\ll1$, together with $\overline\Sigma_k\ll1$. These conditions express the simultaneous scaling of the dimensionless elastic couplings and applied stress.
Using Eqs.~(\ref{eqStrongSigmaFlow}) and
(\ref{eqStrongElasticFlows}), one obtains, to the same order,
\begin{equation}
\begin{aligned}
\partial_t g_{b,k}
&=
\frac{3}{4\pi}g_{b,k}^2+\cdots,
\\
\partial_t g_{\mu,k}
&=
\frac{3}{4\pi}g_{b,k}g_{\mu,k}+\cdots,
\\
\eta_k
&=
\frac{3}{4\pi}g_{b,k}+\cdots.
\end{aligned}
\label{eqStrongRatioFlows}
\end{equation}
Since the infrared limit corresponds to $t=\ln(k/\Lambda)\to-\infty$,
the first equation drives $g_{b,k}$ logarithmically toward zero.
Explicitly, at leading order,
\begin{equation}
g_{b,k}
\simeq
\frac{
g_{b,k_0}
}{
1+
\displaystyle
\frac{3g_{b,k_0}}{4\pi}
\ln\!\left(\frac{k_0}{k}\right)
}.
\label{eqStrongGbSolution}
\end{equation}
Consequently,
\begin{equation}
\eta_k\longrightarrow0
\qquad
(k\to0).
\label{eqStrongEtaZero}
\end{equation}
Within this leading-order strong-tension expansion, the same relations
also imply a residual logarithmic running of the bending normalization:
$Z_k/Z_{k_0}\simeq 1+[3g_{b,k_0}/(4\pi)]\ln(k_0/k)$.
Thus $\eta_k\to0$ signals the suppression of the anomalous
\emph{power-law} scaling, while a logarithmic scale dependence of $Z_k$
remains at this order.

This result can also be expressed directly in terms of the
dimensionful elastic moduli. In $D=2$,
\begin{equation}
\mu_k
=
Z_k^2k^2\overline\mu_k,
\qquad
b_k
=
Z_k^2k^2\overline b_k.
\end{equation}
Using Eq.~(\ref{eqStrongElasticFlows}) together with
$\partial_t\ln Z_k=-\eta_k$, one finds
\begin{equation}
\partial_t\ln\mu_k
=
O(g_{b,k}^2),
\qquad
\partial_t\ln b_k
=
O(g_{b,k}^2).
\label{eqStrongDimensionfulFreeze}
\end{equation}
Within the small-ratio trajectory expansion, the dimensionful in-plane elastic coefficients approach finite nonuniversal values, with relative flow corrections of order $g_{b,k}^2$ and subleading stressed thresholds. The tensionless anomalous power laws cross over to this regime. The strong-tension asymptotics is therefore naturally interpreted
as a crossover toward conventional elasticity.

\subsection{Consequences for elastic observables}

A positive tension introduces a second characteristic scale,
$k_\sigma=\xi_\sigma^{-1}$, in addition to the Ginzburg scale
$k_G=L_G^{-1}$. When $k_\sigma\ll k_G$, the RG flow first enters
the anomalous flat-phase regime and subsequently crosses over to a
tension-dominated regime at $k\simeq k_\sigma$. For leading-power crossover estimates in a membrane of
finite size $L$, we use the matching scale
\begin{equation}
k_{\rm IR}
\sim
\max\!\left(L^{-1},k_\sigma\right).
\label{eqStressIRCutoff}
\end{equation}
This connects the isotensional strong-tension asymptotics directly to
the crossover picture of Sec.~\ref{secFiniteSizeCrossover}.
The matching scale identifies the end of the flat-phase power-law regime;
it does not imply that the full RG flow stops at $k_\sigma$.

When
\begin{equation}
k_{\rm IR}\ll k_G,
\end{equation}
the RG trajectory first enters the anomalous flat regime before
finite size or external stress limits the range of its power laws. The effective
elastic coefficients can then be estimated by evaluating the
tensionless scaling laws at $k_{\rm IR}$:
\begin{equation}
\begin{aligned}
\kappa_{\rm eff}(L,\sigma)
&\sim
\kappa_G
\left(
\frac{k_{\rm IR}}{k_G}
\right)^{-\eta},
\\
Y_{\rm eff}(L,\sigma)
&\sim
Y_G
\left(
\frac{k_{\rm IR}}{k_G}
\right)^{\eta_u},
\end{aligned}
\label{eqStressCutoffModuli}
\end{equation}
where
\begin{equation}
\eta_u=4-D-2\eta.
\end{equation}
Here $\kappa_G$ and $Y_G$ denote the effective bending rigidity and Young modulus ($Y=2b$ for $D=2$) at the
Ginzburg scale. The quantity $\kappa_{\rm eff}$ is the leading-power
estimate of the $q^4$ coefficient obtained by matching at the stress
crossover scale. The residual logarithmic running derived above lies
beyond this matching estimate; for $q\ll k_\sigma$, the flexural
response itself is dominated by the tensile $q^2$ term.

For a sufficiently large membrane, $k_\sigma$ sets the relevant
matching scale. In the anomalous crossover regime $\xi_\sigma\gg L_G$, combining
Eq.~(\ref{eqLsigmaAnomalous}) with
Eq.~(\ref{eqStressCutoffModuli}) gives
\begin{equation}
\begin{aligned}
Y_{\rm eff}(\sigma^{\rm ext})
&\sim
Y_G
\left(
\frac{\sigma^{\rm ext}}{\sigma_G}
\right)^{
\frac{\eta_u}{2-\eta}
},
\\[1mm]
\kappa_{\rm eff}(\sigma^{\rm ext})
&\sim
\kappa_G
\left(
\frac{\sigma^{\rm ext}}{\sigma_G}
\right)^{
-\frac{\eta}{2-\eta}
},
\qquad
\sigma^{\rm ext}>0,
\end{aligned}
\label{eqStressScalingModuli}
\end{equation}
up to nonuniversal amplitudes. These power laws describe the regime in
which the external stress becomes relevant after the flow has entered
the anomalous flat phase. When $k_\sigma$ approaches $k_G$, or
equivalently when $\sigma^{\rm ext}$ becomes of order $\sigma_G$, the
anomalous regime shrinks and the effective coefficients approach their
nonuniversal microscopic values.

The stress dependence of the differential elastic response follows
from the anomalous Hooke law. In the anomalous flat regime,
Eq.~(\ref{eqAnomalousHooke}) gives, for the strain $\Delta e=(D/2)(\rho_{\rm eq}-\rho_{\rm sp})$ selected by the applied tension [defined as in Eq.~(\ref{eqDeltaEDef}) with $\rho_{\rm ext}$ replaced by $\rho_{\rm eq}$],
\begin{equation}
\Delta e
\sim
(\sigma^{\rm ext})^{
\frac{D-2+\eta}{2-\eta}
}.
\label{eqStrongHooke}
\end{equation}
The corresponding differential isotropic modulus is therefore
\begin{equation}
K_{\rm diff}
\equiv
\frac{d\sigma^{\rm ext}}{d(\Delta e)}
\sim
(\sigma^{\rm ext})^{
\frac{\eta_u}{2-\eta}
}.
\label{eqDifferentialModulusStress}
\end{equation}
The same exponent controls the stress dependence of the renormalized
in-plane moduli in Eq.~(\ref{eqStressScalingModuli}). As the stress
moves the cutoff toward the microscopic regime, $K_{\rm diff}$ crosses
over toward a finite, material-dependent value and the stress--strain
relation becomes approximately linear.

This stress-induced suppression of anomalous elasticity is consistent
with the qualitative trends observed in strained graphene.
López-Polín \emph{et al.}~\cite{lopez17} reported an enhanced
mechanical response once a finite tensile strain was applied, and
interpreted it in terms of the suppression of long-wavelength flexural
fluctuations. Atomistic simulations show the same qualitative
strain-induced cutoff of the scale-dependent elastic softening
\cite{los16}. Monte Carlo simulations of the Nelson--Peliti
model~\cite{nelson87} by Ram\'irez \emph{et al.} likewise show that
tension converts the long-wavelength flexural spectrum to a
$q^2$-dominated form and reduces the size dependence of the roughness
to a logarithm~\cite{ramirez24}.

The comparison of different experimental probes requires some care.
In Ref.~\cite{nicholl17}, the strain state was monitored by both
interferometric profilometry and Raman spectroscopy, allowing the
geometrical ``hidden area'' stored in out-of-plane corrugations to be
separated from the microscopic lattice strain. The relevant
distinction concerns the measured mechanical variable as well as the
spatial resolution. Raman frequency shifts primarily probe strain of
the crystalline lattice, whereas interferometric measurements are
sensitive to the global geometrical deformation and consequently to
the release of hidden area as corrugations are flattened. The
anomalous elastic response is thus a collective membrane effect rather
than an indication of anomalous microscopic C--C bond elasticity.

The Poisson ratio provides a complementary illustration. For $D=2$,
\begin{equation}
\nu_{\rm P}
=
\frac{\lambda}{2\mu+\lambda}
=
\frac{b}{\mu}-1.
\label{eqPoissonBMu}
\end{equation}
The value $\nu_{\rm P}=-1/3$ is a standard benchmark of the isotropic
tensionless flat phase in the leading SCSA and NPRG descriptions
\cite{ledoussal92,gazit09,kownacki09}. At finite stress, the anomalous flat-phase power laws cross over
near $k_\sigma$, and the resulting ratio of the
dimensionful elastic moduli depends on the trajectory at which the
tension-dominated regime is entered. The long-wavelength Poisson ratio
therefore crosses over toward a nonuniversal, material-dependent value.
More refined analyses also distinguish the absolute and differential
Poisson ratios in the nonlinear regime~\cite{burmistrov18,burmistrov18b}.

The simulations of Ram\'irez \emph{et al.}~\cite{ramirez24} provide a
useful illustration of this model dependence. Close to the loss of
planar stability, their continuum Nelson--Peliti model~\cite{nelson87}
becomes unstable through $K\to0$ and $\nu_{\rm P}\to-1$, whereas the
atomistic LCBOPII model becomes unstable through $\mu\to0$ and
$\nu_{\rm P}\to+1$. These results concern a model-dependent stability
boundary rather than the universal tensionless flat-phase ratio, but
they illustrate why finite-stress effective Poisson ratios need not
coincide with their infrared zero-stress fixed-point value.

De-wrinkling provides a geometric interpretation of the stress dependence: flattening thermal or structural corrugations releases ``hidden area'' before microscopic lattice stretching dominates. This mechanism has been studied experimentally in suspended graphene~\cite{nicholl17} and numerically in corrugated or defective graphene~\cite{grima15}.

The scales $L_G$ and $\xi_\sigma$ delimit the harmonic, anomalous, and tension-dominated regimes. For $L\ll L_G$, the response is harmonic or microscopic. For
\begin{equation}
L_G\ll L\ll \xi_\sigma,
\end{equation}
the anomalous flat-phase scaling is observable. For
\begin{equation}
L\gtrsim \xi_\sigma
\qquad
(\sigma^{\rm ext}>0),
\end{equation}
the system enters the tension-dominated regime in which the anomalous
renormalization is progressively cut off and the long-wavelength
response crosses over toward conventional elasticity. This
scale-based description is the natural isotensional continuation of
the flat-phase RG flow.

\section{Conclusion}

We have developed a nonperturbative renormalization-group description of crystalline membranes under isotropic mechanical constraints, treating fixed extension and fixed applied stress within a common embedding-field framework. Keeping the running spontaneous squared extension $\rho_k^{(0)}$ explicit makes it possible to distinguish the unconstrained flat-phase minimum from the configuration selected by the mechanical boundary conditions. In the isometric ensemble, the imposed extension determines the internal reaction stress; in the isotensional ensemble, the imposed stress determines the equilibrium extension. This potential-based description makes the relation between stress, imposed extension, and the displacement of the spontaneous minimum particularly transparent. Compared with the perturbative two-field treatment of Guitter \emph{et al.}~\cite{guitter89}, the NPRG formulation accesses this relation directly through the running homogeneous potential. The connection is less explicit in the flexural-only formulation of Shankar and Nelson~\cite{shankar21}, where integrating out the phonons leads to an additional global coupling associated with the constraint.

The resulting scaling laws connect the two ensembles through their equation of state. In the flat-phase scaling regime, the stress-controlled and extension-controlled crossover-length exponents are
\begin{equation}
\nu_\sigma=\frac{1}{2-\eta},
\qquad
\nu_e=\frac{1}{D-2+\eta},
\qquad
\nu_e=\theta\nu_\sigma,
\end{equation}
with $\theta=(2-\eta)/(D-2+\eta)$. The exponent $\theta$ characterizes the singular nonlinear stress--extension response; at fixed extension this singular contribution must be distinguished from the regular Hookean background. Within the homogeneous-sector projection and the stated nonzero scaling-field assumption, the relations describe the stress- and strain-controlled parametrizations of the singular critical response.

Comparison with the perturbative approaches of Aronovitz, Golubovic, and Lubensky~\cite{aronovitz89} and Guitter \emph{et al.}~\cite{guitter89} confirms the common flat-phase scaling structure. In particular, the linear tension-scaling coefficient agrees at the compressible flat-phase fixed point, while the complete RG flows retain their formulation-dependent structure. The flexural-only constrained formulation of Shankar and Nelson~\cite{shankar21} also reproduces the natural-variable exponent relations. Within the homogeneous embedding-field projection, these relations follow from the flat-phase fixed point $\mathbf{P}_4$ and thermodynamic conjugacy. The additional global constrained coupling of the flexural-only theory introduces a distinct RG stability question, to be addressed by the corresponding operator spectrum.

A positive applied tension also introduces the crossover length $\xi_\sigma$, alongside the Ginzburg length $L_G$. When $L_G\ll \xi_\sigma$, anomalous flat-phase elasticity develops over an intermediate range of scales before the long-wavelength response becomes tension dominated. In this regime the flow approaches conventional long-wavelength elastic behavior, with nonuniversal limiting in-plane moduli. This scale separation provides a direct route for interpreting finite-size and finite-stress mechanical measurements.

Two directions follow naturally from these results. A comparison of the constrained operator spectra and an explicit treatment of the global constrained mode could establish whether the additional fixed point of the reduced flexural theory represents a genuinely distinct universal regime or is specific to that RG representation. Extending the analysis of constrained fluctuations beyond the homogeneous sector, together with systematic finite-size simulations and measurements across $L_G$ and $\xi_\sigma$, would provide further tests of the predicted equation of state and crossover laws.

\ifuserevtex
\begin{acknowledgments}
All calculations presented in this article were performed prior to the emergence of generative artificial intelligence (AI) tools. The authors used ChatGPT (OpenAI) solely to assist with language editing and improve the clarity of the manuscript. The authors take full responsibility for the final content.
\end{acknowledgments}
\else
\section*{Acknowledgments}
All calculations presented in this article were performed prior to the emergence of generative artificial intelligence (AI) tools. The authors used ChatGPT (OpenAI) solely to assist with language editing and improve the clarity of the manuscript. The authors take full responsibility for the final content.
\fi

\appendix

\section{Fixed-extension potential projection and response scaling}
\label{app:isometric-linearization}

We give the algebra underlying the isometric projection. From the running
homogeneous potential,
\begin{equation}
U_k(\rho)=\frac{D^2}{8}K_k(\rho-\rho_k^{(0)})^2,
\qquad \sigma_k(\rho)=\frac2D U_k'(\rho),
\end{equation}
one obtains at fixed $\rho$
\begin{equation}
\partial_t\sigma_k(\rho)
=\frac D2(\partial_tK_k)(\rho-\rho_k^{(0)})
-\frac D2K_k\partial_t\rho_k^{(0)}.
\end{equation}
At the instant $\rho=\rho_k^{(0)}$, the first term vanishes.
The derivative is nevertheless nonzero because $\rho$ is held fixed
rather than transported along the moving minimum.

With the regulator (\ref{eqcut}), differentiation of the flexural
part of the Wetterich trace gives
\begin{equation}
\left.\partial_t\sigma_k(\rho)\right|_{\rho}
=-\frac{d_cK_k}{2}\int_{\mathbf q}
\frac{q^2\partial_tR_k(q)}
{[Z_kq^4+\sigma_k(\rho)q^2+R_k(q)]^2}.
\end{equation}
At zero instantaneous stress, the definition
(\ref{eqTh}) implies
\begin{equation}
\int_{\mathbf q}\frac{q^2\partial_tR_k(q)}
{[Z_kq^4+R_k(q)]^2}
=\frac{4v_D k^{D-2}}{Z_k}l_{100}^{D+2}(0).
\label{eqAppThresholdNormalization}
\end{equation}
Equation~(\ref{eqRGzeta}) and the definition
$\rho_k^{(0)}=Z_k^{-1}k^{D-2}\overline\rho_k$ similarly yield
\begin{equation}
\partial_t\rho_k^{(0)}
=\frac{4v_D}{D}d_c\,\frac{k^{D-2}}{Z_k}
l_{100}^{D+2}(0),
\label{eqAppRhoFlowDimensionful}
\end{equation}
which verifies the projection of the $q^2$ coefficient at the
running spontaneous minimum within the flexural flat-phase
approximation. The cancellation of explicit scaling terms in the
last conversion follows directly from
$\eta_k=-\partial_t\ln Z_k$.

To linearize the fixed-extension homogeneous sector, first keep the
running spontaneous minimum and the externally fixed extension separate. The
infrared limit $\rho_{\rm sp}=\lim_{k\to0}\rho_k^{(0)}$ is a fixed
\emph{dimensionful} reference along each chosen microscopic RG
trajectory, whereas $\rho_k^{(0)}$ is a moving finite-$k$ minimum.
Introduce the dimensionless combinations
\begin{equation}
\begin{aligned}
 \Delta\overline\rho_k&=Z_k k^{2-D}(\rho_{\rm ext}-\rho_{\rm sp}),\\
 b_k^{\rm ref}&=Z_k k^{2-D}(\rho_{\rm sp}-\rho_k^{(0)}),\\
 \overline\sigma_k^{\rm int}&=\frac{\sigma_k^{\rm int}}{Z_k k^2}
 =\frac D2\overline K_k(\Delta\overline\rho_k+b_k^{\rm ref}).
\end{aligned}
\label{eqAppIsoMFields}
\end{equation}
The symbol $b_k^{\rm ref}$ here denotes only the reference-offset
variable, not the in-plane elastic combination $\overline b_k$.
The two fixed dimensionful extensions imply, without a loop
approximation,
\begin{equation}
\boxed{\partial_t\Delta\overline\rho_k=-y_k\Delta\overline\rho_k,\qquad
 y_k=D-2+\eta_k.}
\label{eqAppIsoMGBeta}
\end{equation}
By contrast, since the spontaneous minimum runs,
\begin{equation}
\partial_t b_k^{\rm ref}=-y_k b_k^{\rm ref}-A_k,
\qquad A_k\equiv Z_k k^{2-D}\partial_t\rho_k^{(0)}.
\label{eqAppIsoMBBeta}
\end{equation}
In the flat-phase flexural approximation, the minimum-flow
equation (\ref{eqRGzeta}) gives
\begin{equation}
 A_k=\frac{4v_Dd_c}{D}\,l_{100}^{D+2}(0).
\label{eqAppIsoMSourceA}
\end{equation}
Here and in the next equation the threshold functions are those of
the flat-phase reduction: extending this result to a constrained
finite-stress RG trajectory requires the stressed flow of the entire
potential, not simply the substitution of a stressed argument in the
right-hand side.

Using the product rule in Eq.~(\ref{eqAppIsoMFields}) gives the
\emph{absolute} dimensionless stress flow
\begin{equation}
\boxed{\begin{aligned}
\partial_t\overline\sigma_k^{\rm int}
={}&\left[-y_k+\partial_t\ln\overline K_k\right]
\overline\sigma_k^{\rm int}\\
&-\frac D2\overline K_k A_k.
\end{aligned}}
\label{eqAppIsoMAbsoluteBeta}
\end{equation}
The inhomogeneous term is the moving-minimum contribution. In
particular, at $\overline\sigma_k^{\rm int}=0$ the right-hand side is
$-D\overline K_k A_k/2$, normally nonzero. Substituting
Eqs.~(\ref{eqIsoMKBeta}) and (\ref{eqAppIsoMSourceA}) into
Eq.~(\ref{eqAppIsoMAbsoluteBeta}) yields exactly
Eq.~(\ref{eqIsoMStressBetaExplicit}); the calculation from
$\overline\mu_k$ and $\overline b_k$ is therefore an independent
algebraic check of the affine identity.

Now hold the reference offset $b_k^{\rm ref}$ and the running bulk
modulus fixed when taking the differential variation with respect
to the imposed extension along the homogeneous equation of state. At a given $k$,
\begin{equation}
\delta\overline\sigma_k^{\rm int}
=\frac D2\overline K_k\,\delta(\Delta\overline\rho_k),
\qquad \delta(\Delta\overline\rho_k)=Z_k k^{2-D}\,\delta\rho_{\rm ext}.
\end{equation}
Consequently,
\begin{equation}
\partial_t\delta\overline\sigma_k^{\rm int}
=\left[-y_k+\partial_t\ln\overline K_k\right]
\delta\overline\sigma_k^{\rm int}.
\label{eqAppIsoMTangentBeta}
\end{equation}
The distinction is between the \emph{differential stress response}
with respect to imposed extension and the \emph{absolute} stress: the inhomogeneous source in
Eq.~(\ref{eqAppIsoMAbsoluteBeta}) disappears from the differential-response equation
only if both perturbations share the same running $\overline K_k$ and
running reference flow. These are the assumptions of the
homogeneous reference projection; they do not follow automatically
for two different constrained fluctuation measures at finite stress.

For completeness, write the hypothetical enlarged autonomous RG system
as $\partial_t\mathbf c=\boldsymbol\beta_{\mathbf c}(\mathbf c,\Delta\overline\rho)$,
$\partial_t(\Delta\overline\rho)=-[D-2+\eta(\mathbf c,\Delta\overline\rho)]\Delta\overline\rho$, where $\mathbf c$ contains
all remaining constrained couplings. \emph{If} a constrained fixed
point $(\mathbf c_*,0)$ exists and the beta functions are
differentiable there, its Jacobian takes the block-triangular form
\begin{equation}
\left.\frac{\partial(\boldsymbol\beta_{\mathbf c},\beta_{\Delta\overline\rho})}
{\partial(\mathbf c,\Delta\overline\rho)}\right|_*
=\begin{pmatrix}
\mathsf J_{\mathbf c\mathbf c}&\mathbf w\\
\mathbf 0^{\rm T}&-y_*
\end{pmatrix},\qquad y_*=D-2+\eta.
\label{eqAppIsoMConditionalJacobian}
\end{equation}
Here $\mathsf J_{\mathbf c\mathbf c}
=\left.\partial\boldsymbol\beta_{\mathbf c}/\partial\mathbf c\right|_*$
is the stability matrix for the couplings $\mathbf c$, while
$\mathbf w=\left.\partial\boldsymbol\beta_{\mathbf c}/
\partial(\Delta\overline\rho)\right|_*$ describes their linear
coupling to the imposed-extension perturbation.
Thus $-y_*$ is one eigenvalue \emph{conditional on the existence of
this fixed point and on identifying $\Delta\overline\rho$ as the relevant homogeneous
scaling field}. The remaining eigenvalues, and whether the constrained
infrared theory actually possesses such a fixed point in the complete
operator space, are not established by this argument. In particular,
Eq.~(\ref{eqAppIsoMConditionalJacobian}) must not be mistaken for an
explicit calculation of $\mathsf J_{\mathbf c\mathbf c}$.

\section{Stressed threshold functions}
\label{app:thresholds}

For the flexural projection of the Wetterich flow at nonzero stress,
we use the dimensionless stress variable
\begin{equation}
\overline{\tau}_k=\frac{\tau_k}{Z_k k^2}.
\label{eqDimensionlessTau}
\end{equation}
It coincides with $\overline\sigma_k(\rho)$ of Eq.~(\ref{eqIsoMStressedThresholdFlow}). The corresponding functions entering the \emph{flexural contribution}
to the running flow have the form
\begin{equation}
\begin{split}
l_{a00}^{D+s}(\overline{\tau}_k)
={}&-\frac{Z_k^a k^{4a-D-s}}{4v_D}\,
\widehat{\partial}_t
\int\frac{d^Dq}{(2\pi)^D}\,q^s\\
&\times\left[Z_kq^4+Z_kk^2\overline{\tau}_k q^2+R_k(q)\right]^{-a}.\rule[-2.5ex]{0pt}{0pt}
\end{split}
\label{eqThs}
\end{equation}
Here \(\widehat{\partial}_t\) acts on the regulator only. In the
infrared flat-phase projection employed in the main text, the phonon
threshold contributions decouple as their dimensionless stiffnesses
become large, leaving these flexural functions as the leading loop
terms. This asymptotic argument does not by itself establish the
validity of the same reduction along every finite-stress RG
trajectory.

For the regulator of Eq.~(\ref{eqcut}), these functions can be expressed
in the stable regulated flat sector $\overline\tau_k>-1$, where the denominator remains positive throughout the integration range:
\begin{widetext}
\begin{equation}
\begin{split}
l_{a00}^{D+s}(\overline{\tau}_k)
&=
\frac{(4-\eta_k)a}{D+s}\,
{}_2F_1\left(
1+a,\frac{D+s}{2};
\frac{D+s+2}{2};
-\overline{\tau}_k
\right)\\
&\quad+
\frac{a\eta_k}{D+s+4}\,
{}_2F_1\left(
1+a,\frac{D+s+4}{2};
\frac{D+s+6}{2};
-\overline{\tau}_k
\right).
\end{split}
\label{eqThres}
\end{equation}
\end{widetext}
At and beyond $\overline\tau_k=-1$ on the compressive side, the quadratic flat-state propagator develops a zero or negative mode, and the formula cannot be used as a regular real-valued flat-phase threshold without treating the instability.

The same stressed thresholds determine the running bending normalization. To make the strong-tension coefficient explicit, we evaluate the flexural contribution to the $p^4$ projection following the flat-phase infrared limit.

For $D=2$ and codimension $d_c=1$, the retained transverse-vertex contraction gives

\begingroup
\begin{equation*}
\begin{aligned}
\eta_k&=\frac{3\overline b_k}{8\pi}\,l_{100}^{2}(x),\\
l_{100}^{2}(x)&=\frac12\int_0^1du\,
\frac{4-\eta_k+\eta_k u^2}{(1+xu)^2},\\
x&=\overline\sigma_k^{\rm ext}.
\end{aligned}
\end{equation*}
\endgroup
Here the factor $3/8$ is the transverse angular average $\langle\sin^4\varphi\rangle$ in two dimensions; the remaining normalization follows from the regulator derivative in Eq.~(\ref{eqThs}). The integral has the representation $l_{100}^2(x)=[(4-\eta_k)J_0(x)+\eta_k J_2(x)]/2$, with
\begingroup
\begin{equation*}
\begin{aligned}
J_0(x)&=(1+x)^{-1},\quad J_2(0)=\frac13,\\
J_2(x)&=x^{-3}\bigl[1+x-2\ln(1+x)\\
&\hspace{16mm}-(1+x)^{-1}\bigr].
\end{aligned}
\end{equation*}
\endgroup
At $x=0$ the expression reproduces $\eta_k=6\overline b_k/(8\pi+\overline b_k)$, i.e., the tensionless projection of Eq.~(\ref{eqetak}). At $x\gg1$, for $g_{b,k}=\overline b_k/x\ll1$, it yields
\begingroup
\begin{equation*}
\eta_k=\frac{3}{4\pi}\,\frac{\overline b_k}{x}
+O\!\left(\frac{\overline b_k}{x^2},
\frac{\overline b_k^2}{x^2}\right).
\end{equation*}
\endgroup
The leading coefficient enters Eq.~(\ref{eqStrongElasticFlows}) through the $2\eta_k$ terms of the elastic beta functions; the explicit $l_{200}^{6}(x)$ loop corrections are asymptotically smaller at fixed couplings. This statement applies to the flat-phase flexural projection specified above.

\section{Details of the Guitter \emph{et al.} scaling analysis}
\label{app:GDdetails}

This appendix reconstructs explicitly the part of the perturbative scaling argument of Guitter \emph{et al.} for a flat polymerized membrane that is useful for comparison with the NPRG formulation developed in the main text. We supply intermediate algebra and clarify several normalization and notation steps in the published analysis. This detailed reconstruction is intended as a constructive clarification of the original calculation. In particular, we
distinguish carefully the renormalized parameter $\widehat\tau_R$ entering
the linear strain term from the macroscopic force $f$ conjugate to the
homogeneous extension. We also make explicit the passage from the
Callan--Symanzik equation to the homogeneous RG equation used to derive
the scaling forms.

Throughout this appendix we use the perturbative flat-phase
parametrization of Ref.~\cite{guitter89}. Internal-coordinate indices are
denoted by Greek letters $\alpha,\beta,\ldots$, consistently with the
notation of the main text.

\subsection{Flat Hamiltonian and notation}

After separating in-plane and flexural fluctuations and rescaling the
fields by the bare bending rigidity, the flat-phase Hamiltonian can be
written as
\begin{equation}
\begin{split}
\mathcal H_{\rm flat}
=
\int d^D x\,\Big[
&\frac{1}{2}
\bigl(\partial^2\widetilde{\mathbf h}\bigr)^2
+
\widehat\mu_0\,
u_{\alpha\beta}u_{\alpha\beta}
\\
&+
\frac{\widehat\lambda_0}{2}
u_{\alpha\alpha}^2
+
\widehat\tau_0\,u_{\alpha\alpha}
\Big],
\end{split}
\label{app:eqGDflatBare}
\end{equation}
where
\begin{equation}
u_{\alpha\beta}
=
\frac{1}{2}
\left(
\partial_\alpha\widetilde u_\beta
+
\partial_\beta\widetilde u_\alpha
+
\partial_\alpha\widetilde{\mathbf h}\cdot
\partial_\beta\widetilde{\mathbf h}
\right).
\label{app:eqGDstrain}
\end{equation}
The bare quantities rescaled by the bending rigidity are related to the original elastic
parameters by
\begin{equation}
\begin{aligned}
\widetilde{\mathbf u}&=\kappa_0\mathbf u,
&\widetilde{\mathbf h}&=\kappa_0^{1/2}\mathbf h,\\
\widehat\mu_0&=\kappa_0^{-2}\mu_0,
&\widehat\lambda_0&=\kappa_0^{-2}\lambda_0,\\
\widehat\tau_0&=\kappa_0^{-1}\tau_0.&&
\end{aligned}
\label{app:eqGDrescalings}
\end{equation}

It is convenient to decompose the strain into its trace and traceless
parts,
\begin{equation}
v
=
u_{\alpha\alpha},
\qquad
v_{\alpha\beta}
=
u_{\alpha\beta}
-
\frac{v}{D}\delta_{\alpha\beta}.
\label{app:eqGDtraceDecomp}
\end{equation}
Since
\begin{equation}
u_{\alpha\beta}u_{\alpha\beta}
=
v_{\alpha\beta}v_{\alpha\beta}
+
\frac{1}{D}v^2,
\end{equation}
Eq.~(\ref{app:eqGDflatBare}) becomes
\begin{equation}
\mathcal H_{\rm flat}
=
\int d^D x
\left[
\frac{1}{2}
\bigl(\partial^2\widetilde{\mathbf h}\bigr)^2
+
\widehat\mu_0\,
v_{\alpha\beta}v_{\alpha\beta}
+
\frac{\widehat K_0}{2}v^2
+
\widehat\tau_0 v
\right],
\label{app:eqGDflatBareK}
\end{equation}
with
\begin{equation}
\widehat K_0
=
\widehat\lambda_0
+
\frac{2}{D}\widehat\mu_0.
\label{app:eqGDKbare}
\end{equation}
The classically stable elastic domain is
\begin{equation}
\widehat\mu_0>0,
\qquad
\widehat K_0>0.
\label{app:eqGDstability}
\end{equation}

\subsection{Multiplicative renormalization}

The linearized rotational Ward identities allow the renormalized
Hamiltonian to retain the same functional structure. Introducing a
renormalization scale $M$ and
\begin{equation}
\varepsilon=4-D,
\end{equation}
one writes
\begin{equation}
\begin{split}
\mathcal H_{\rm flat}
=
\int d^D x\,\Big[
&\frac{Z}{2}
\bigl(\partial^2\widetilde{\mathbf h}_R\bigr)^2
+
M^\varepsilon Z_\mu\overline\mu_R
(v_{\alpha\beta}^{R})^2
\\
&+
M^\varepsilon Z_K
\frac{\overline K_R}{2}(v^R)^2
+
Z_\tau\widehat\tau_R v^R
\Big].
\end{split}
\label{app:eqGDrenH}
\end{equation}
The renormalized fields are chosen as
\begin{equation}
\widetilde{\mathbf u}_R
=
Z^{-1}\widetilde{\mathbf u},
\qquad
\widetilde{\mathbf h}_R
=
Z^{-1/2}\widetilde{\mathbf h},
\label{app:eqGDfieldRen}
\end{equation}
and the renormalized couplings satisfy
\begin{equation}
\overline\mu_R
=
M^{-\varepsilon}Z^2Z_\mu^{-1}\widehat\mu_0,
\qquad
\overline K_R
=
M^{-\varepsilon}Z^2Z_K^{-1}\widehat K_0,
\label{app:eqGDcouplingRen}
\end{equation}
while
\begin{equation}
\widehat\tau_R
=
ZZ_\tau^{-1}\widehat\tau_0.
\label{app:eqGDtauRen}
\end{equation}
Thus $\overline\mu_R$ and $\overline K_R$ are dimensionless and follow the overbar convention used throughout the article, whereas
$\widehat\tau_R$ has the canonical dimension of a squared momentum and is therefore not part of this dimensionless set.

\subsection{Wilson functions and invariant elastic boundaries}

At fixed bare parameters, define
\begin{equation}
\beta_\mu
=
M
\left.
\frac{\partial\overline\mu_R}{\partial M}
\right|_0,
\qquad
\beta_K
=
M
\left.
\frac{\partial\overline K_R}{\partial M}
\right|_0,
\label{app:eqGDbeta}
\end{equation}
and
\begin{equation}
\gamma
=
M
\left.
\frac{\partial\ln Z}{\partial M}
\right|_0,
\qquad
\gamma_\tau
=
M
\left.
\frac{\partial\ln\widehat\tau_R}{\partial M}
\right|_0.
\label{app:eqGDgammaDefs}
\end{equation}
From Eq.~(\ref{app:eqGDcouplingRen}) one obtains
\begin{align}
0
={}&
\varepsilon
+
\frac{\beta_\mu}{\overline\mu_R}
+
\beta_\mu\,
\partial_{\overline\mu_R}\ln Z_\mu
+
\beta_K\,
\partial_{\overline K_R}\ln Z_\mu
-
2\gamma,
\label{app:eqGDbetaMuImplicit}
\\
0
={}&
\varepsilon
+
\frac{\beta_K}{\overline K_R}
+
\beta_\mu\,
\partial_{\overline\mu_R}\ln Z_K
+
\beta_K\,
\partial_{\overline K_R}\ln Z_K
-
2\gamma.
\label{app:eqGDbetaKImplicit}
\end{align}
Furthermore,
\begin{equation}
\gamma
=
\beta_\mu
\partial_{\overline\mu_R}\ln Z
+
\beta_K
\partial_{\overline K_R}\ln Z,
\label{app:eqGDgamma}
\end{equation}
and Eq.~(\ref{app:eqGDtauRen}) gives
\begin{equation}
\gamma_\tau
=
-\beta_\mu
\partial_{\overline\mu_R}
\ln\!\left(Z_\tau Z^{-1}\right)
-
\beta_K
\partial_{\overline K_R}
\ln\!\left(Z_\tau Z^{-1}\right).
\label{app:eqGDgammaTau}
\end{equation}

On the critical surface $\widehat\tau_0=0$, the boundaries
$\widehat\mu_0=0$ and $\widehat K_0=0$ are invariant under
renormalization. The first is protected by a global shear symmetry,
whereas the second is protected by a global isotropic dilation of the
in-plane phonon field. Hence
\begin{equation}
\widehat\mu_0=0
\Longleftrightarrow
\overline\mu_R=0,
\qquad
\widehat K_0=0
\Longleftrightarrow
\overline K_R=0.
\label{app:eqGDinvariantBoundaries}
\end{equation}
This observation is important below because the affine-shift
argument requires a nonvanishing compression modulus.

\subsection{Callan--Symanzik equation and homogeneous RG equation}
\label{app:GDCS}

Let
$\Gamma_R^{(n_h,n_u)}$
denote a renormalized 1PI vertex with $n_h$ external flexural legs and
$n_u$ external phonon legs. The vertex satisfies
\begin{equation}
\begin{split}
\Bigg[
&M\frac{\partial}{\partial M}
+
\beta_\mu
\frac{\partial}{\partial\overline\mu_R}
+
\beta_K
\frac{\partial}{\partial\overline K_R}
\\
&-
\left(
\frac{n_h}{2}+n_u
\right)\gamma
+
\gamma_\tau\widehat\tau_R
\frac{\partial}{\partial\widehat\tau_R}
\Bigg]
\Gamma_R^{(n_h,n_u)}
=
0.
\end{split}
\label{app:eqGDCS}
\end{equation}

Combining Eq.~(\ref{app:eqGDCS}) with canonical dimensional analysis
gives the homogeneous form
\begin{equation}
\begin{split}
\Bigg[
&\sum_i p_i\frac{\partial}{\partial p_i}
+
\frac{n_h}{2}(D-4+\gamma)
+
n_u(D-3+\gamma)
-D
\\
&+
(2-\gamma_\tau)
\widehat\tau_R
\frac{\partial}{\partial\widehat\tau_R}
\Bigg]
\Gamma_R^{(n_h,n_u)}
\\
&=
\left[
\beta_\mu
\frac{\partial}{\partial\overline\mu_R}
+
\beta_K
\frac{\partial}{\partial\overline K_R}
\right]
\Gamma_R^{(n_h,n_u)}.
\end{split}
\label{app:eqGDhomogeneousGeneral}
\end{equation}
This is the equation directly used to derive the momentum- and
$\widehat\tau_R$-scaling forms below. In the original presentation,
the corresponding step is sometimes described simply as following
from the ``RG equation''. Writing Eq.~(\ref{app:eqGDhomogeneousGeneral})
explicitly makes the scaling operator unambiguous.

\subsection{Free-membrane fixed point}

At a fixed point
$(\overline\mu_R^*,\overline K_R^*)$,
\begin{equation}
\beta_\mu^*
=
\beta_K^*
=
0.
\end{equation}
For the free membrane,
$\widehat\tau_R=0$.
Setting $(n_h,n_u)=(2,0)$ in
Eq.~(\ref{app:eqGDhomogeneousGeneral}) gives
\begin{equation}
\left[
\sum_i p_i\frac{\partial}{\partial p_i}
-
(4-\gamma^*)
\right]
\Gamma^{(2,0)}(p)
=
0,
\end{equation}
and therefore
\begin{equation}
\Gamma^{(2,0)}(p)
\sim
p^{4-\gamma^*}.
\label{app:eqGDfreeFlexural}
\end{equation}
The anomalous flexural exponent in the notation of the main text is thus
\begin{equation}
\eta
=
\gamma^*.
\label{app:eqGDEtaIdentification}
\end{equation}

Likewise, for $(n_h,n_u)=(0,2)$ one finds
\begin{equation}
\Gamma^{(0,2)}(p)
\sim
p^{2+\varepsilon-2\gamma^*},
\end{equation}
so that
\begin{equation}
\eta_u
=
\varepsilon-2\eta
=
4-D-2\eta.
\label{app:eqGDWardEta}
\end{equation}

\subsection{Stretched background and rotational Ward identity}

Consider a homogeneous stretched background,
\begin{equation}
\partial_\alpha
\widetilde u_\beta^R
=
(\zeta-1)\delta_{\alpha\beta},
\qquad
\widetilde{\mathbf h}_R=0,
\label{app:eqGDstretchedBackground}
\end{equation}
where $\zeta=1$ is the perturbative reference flat configuration. Define
\begin{equation}
\mathcal G(\zeta)
=
\frac{1}{V_D}
\Gamma
\left[
\widetilde{\mathbf h}_R=0,
\,
\widetilde u_\beta^R
=
(\zeta-1)x^\beta
\right].
\label{app:eqGDuniformPotential}
\end{equation}
The macroscopic force conjugate to the homogeneous extension is
\begin{equation}
f
=
\frac{\partial\mathcal G}{\partial\zeta}.
\label{app:eqGDforceDef}
\end{equation}

The residual rotational invariance relates this force to the coefficient
of the $p^2$ term in the flexural two-point vertex. At the linearized level,
\begin{equation}
\begin{aligned}
\delta h_a(\mathbf x)
&=A_{\alpha a}x^\alpha,\\
\delta u_\alpha(\mathbf x)
&=-A_{\alpha a}h_a(\mathbf x)
-\frac{1}{2}(A_\alpha\!\cdot A_\beta)x^\beta.
\end{aligned}
\label{app:eqGDRotation}
\end{equation}
For a physical membrane with $d_c=1<D=2$, a nonzero slope matrix cannot satisfy $A_\alpha\cdot A_\beta=c\,\delta_{\alpha\beta}$: its rank is at most $d_c$. We therefore use the trace of an arbitrary infinitesimal slope matrix,
\begin{equation}
c\equiv\frac1D\sum_{\alpha=1}^D\sum_{a=1}^{d_c}A_{\alpha a}^2,
\label{app:eqGDIsotropicSlope}
\end{equation}
so that the trace (isotropic) part of the quadratic in-plane shift corresponds to $\delta\zeta=-c/2$. The traceless part has no contribution to the first variation of an isotropic background potential. This argument does not require $d_c\ge D$.
Expanding the rotational invariance identity to order $A^2$ gives a
balance between the variation of the homogeneous potential and the
quadratic flexural term. Since
\begin{equation}
\Gamma^{(2,0)}(p)
=
\Gamma^{(2,0)}(0)
+
\left.
\frac{\partial\Gamma^{(2,0)}}{\partial p^2}
\right|_{p^2=0}
p^2
+
O(p^4),
\end{equation}
the constant-slope configuration probes the $p^2$ coefficient.
Using the Hamiltonian and thermodynamic force definition of Ref.~\cite{guitter89}, the rotational Ward identity reads
\begin{equation}
f
=
+D
\left.
\frac{\partial
\Gamma^{(2,0)}(p^2,\widehat\tau_R)}
{\partial p^2}
\right|_{p^2=0}.
\label{app:eqGDforceWard}
\end{equation}
Indeed, for a homogeneous background $m=\zeta-1$, one obtains $f=D(\widehat\tau_0+D\widehat K_0m)$, while the flexural $p^2$ coefficient is $\widehat\tau_0+D\widehat K_0m$. With the force convention $f=\partial F/\partial\zeta$ adopted here, the homogeneous energy gives the positive sign displayed above; the printed sign of Eq.~(B30) in Ref.~\cite{guitter89} corresponds to the opposite algebraic sign. The comparison uses the force and flexural-vertex definitions consistently throughout.

\subsection{Homogeneous scaling form of the flexural two-point vertex}
\label{app:GDhomogeneousScaling}

At a fixed point, Eq.~(\ref{app:eqGDhomogeneousGeneral}) gives
\begin{equation}
\left[
2p^2\frac{\partial}{\partial p^2}
-
4+\gamma^*
+
(2-\gamma_\tau^*)
\widehat\tau_R
\frac{\partial}{\partial\widehat\tau_R}
\right]
\Gamma^{(2,0)}
(p^2,\widehat\tau_R)
=
0.
\label{app:eqGDhomogeneousTwoPoint}
\end{equation}
Use the ansatz
\begin{equation}
\Gamma^{(2,0)}
(p^2,\widehat\tau_R)
=
\widehat\tau_R^{\,A}
g\!\left(
p^2\widehat\tau_R^{-B}
\right).
\label{app:eqGDscalingAnsatz}
\end{equation}
With
\begin{equation}
x
=
p^2\widehat\tau_R^{-B},
\end{equation}
one has
\begin{equation}
2p^2
\frac{\partial\Gamma^{(2,0)}}{\partial p^2}
=
2x\widehat\tau_R^{\,A}g'(x)
\end{equation}
and
\begin{equation}
\widehat\tau_R
\frac{\partial\Gamma^{(2,0)}}
{\partial\widehat\tau_R}
=
\widehat\tau_R^{\,A}
\left[
A g(x)-B xg'(x)
\right].
\end{equation}
Substitution requires
\begin{equation}
2-(2-\gamma_\tau^*)B
=
0,
\qquad
(2-\gamma_\tau^*)A
-
(4-\gamma^*)
=
0,
\end{equation}
hence
\begin{equation}
B
=
\frac{2}{2-\gamma_\tau^*},
\qquad
A
=
\frac{4-\gamma^*}{2-\gamma_\tau^*}.
\label{app:eqGDAB}
\end{equation}
Therefore
\begin{equation}
\boxed{
\Gamma^{(2,0)}
(p^2,\widehat\tau_R)
=
\widehat\tau_R^{
\frac{4-\gamma^*}{2-\gamma_\tau^*}
}
g\!\left(
p^2
\widehat\tau_R^{
-\frac{2}{2-\gamma_\tau^*}
}
\right)
}.
\label{app:eqGDscalingTwoPoint}
\end{equation}

Differentiating with respect to $p^2$ gives
\begin{equation}
\left.
\frac{\partial\Gamma^{(2,0)}}
{\partial p^2}
\right|_{p^2=0}
\sim
\widehat\tau_R^{
\frac{2-\gamma^*}{2-\gamma_\tau^*}
},
\label{app:eqGDp2Scaling}
\end{equation}
and therefore
\begin{equation}
f
\sim
\widehat\tau_R^{
\frac{2-\gamma^*}{2-\gamma_\tau^*}
}.
\label{app:eqGDforceTau}
\end{equation}

\subsection{Scaling of the uniform extension and equation of state}

Introduce
\begin{equation}
m
\equiv
\zeta-1.
\label{app:eqGDmDef}
\end{equation}
Since
$\partial_\alpha\widetilde u_\beta^R=m\delta_{\alpha\beta}$,
the scaling dimension of $m$ is that of $\partial u$:
\begin{equation}
y_m
=
D-2+\gamma^*.
\label{app:eqGDym}
\end{equation}
The relevant variable $\widehat\tau_R$ has RG eigenvalue
\begin{equation}
y_\tau
=
2-\gamma_\tau^*.
\label{app:eqGDytau}
\end{equation}
Homogeneity then gives
\begin{equation}
m
\sim
\widehat\tau_R^{
\frac{D-2+\gamma^*}
{2-\gamma_\tau^*}
}.
\label{app:eqGDmTau}
\end{equation}

Equivalently, the uniform effective potential has the scaling form
\begin{equation}
\mathcal G(\zeta,\widehat\tau_R)
=
\widehat\tau_R^{
\frac{D}{2-\gamma_\tau^*}
}
Y\!\left[
(\zeta-1)
\widehat\tau_R^{
-\frac{D-2+\gamma^*}
{2-\gamma_\tau^*}
}
\right].
\label{app:eqGDuniformScaling}
\end{equation}
Stationarity fixes the argument of $Y$ to a constant and reproduces
Eq.~(\ref{app:eqGDmTau}).

Eliminating $\widehat\tau_R$ between
Eqs.~(\ref{app:eqGDforceTau}) and (\ref{app:eqGDmTau}) gives
\begin{equation}
f
\sim
|\zeta-1|^{\theta_{\rm aff}},
\qquad
\theta_{\rm aff}
=
\frac{2-\gamma^*}
{D-2+\gamma^*}.
\label{app:eqGDthetaGamma}
\end{equation}
Using our notation, in which the exponent denoted $\eta'$ by Guitter \emph{et al.} is written simply as $\eta$, one has $\eta=\gamma^*$ at the fixed point. Hence
\begin{equation}
\boxed{
\theta_{\rm aff}
=
\frac{2-\eta}
{D-2+\eta}
}.
\label{app:eqGDtheta}
\end{equation}
Equation~(\ref{app:eqGDtheta}) is the same relation as Eq.~(6.9) of Guitter \emph{et al.} and as the stress-controlled scaling relation of Aronovitz, Golubovic, and Lubensky~\cite{aronovitz89,guitter89}.

\subsection{Correlation length}

Since the RG eigenvalue of $\widehat\tau_R$ is
$y_\tau=2-\gamma_\tau^*$, the infrared length scale is
\begin{equation}
\xi
\sim
\widehat\tau_R^{
-\frac{1}{2-\gamma_\tau^*}
}.
\label{app:eqGDXiBeforeWard}
\end{equation}
At this stage the result still contains $\gamma_\tau^*$. Its
elimination requires the affine-shift identity derived next.

\subsection{\texorpdfstring{Affine shift and the relation between
$\gamma_\tau$ and $\gamma$}{Affine shift and the relation between gamma_tau and gamma}}
\label{app:GDaffineShift}

For nonzero compression modulus, the bare linear term can be absorbed
by the affine redefinition
\begin{equation}
\widetilde u'_\alpha(\mathbf x)
=
\widetilde u_\alpha(\mathbf x)
+
x^\alpha
\frac{\widehat\tau_0}
{D\widehat K_0}.
\label{app:eqGDAffineShiftBare}
\end{equation}
Then
\begin{equation}
u'_{\alpha\beta}
=
u_{\alpha\beta}
+
\frac{\widehat\tau_0}
{D\widehat K_0}
\delta_{\alpha\beta},
\end{equation}
so that
\begin{equation}
v'_{\alpha\beta}
=
v_{\alpha\beta},
\qquad
v'
=
v+\frac{\widehat\tau_0}{\widehat K_0}.
\end{equation}
Substitution into Eq.~(\ref{app:eqGDflatBareK}) gives
\begin{equation}
\begin{split}
\mathcal H_{\rm flat}
(\widetilde{\mathbf h},\widetilde{\mathbf u};
\widehat\mu_0,\widehat K_0,\widehat\tau_0)
={}&
\mathcal H_{\rm flat}
(\widetilde{\mathbf h},\widetilde{\mathbf u}';
\widehat\mu_0,\widehat K_0,0)
\\
&-
V_D
\frac{\widehat\tau_0^2}
{2\widehat K_0}.
\end{split}
\label{app:eqGDAffineBareIdentity}
\end{equation}
With the same affine-shift and Hamiltonian conventions, completing the square yields the negative field-independent term in Eq.~(\ref{app:eqGDAffineBareIdentity}); Eq.~(B38) of Ref.~\cite{guitter89} prints a positive sign. Its structure is the perturbative counterpart of the constant $-(\sigma^{\rm ext})^2/(2K)$ obtained by completing the square in Eq.~(\ref{eqCompleteSquare}). The same identity therefore holds for the effective action modulo a field-independent constant.

In renormalized variables, the shift is controlled by
\begin{equation}
a_{\rm aff}
(\overline\mu_R,\overline K_R)
\equiv
\frac{1}{D\overline K_R}
\frac{Z_\tau}
{M^\varepsilon Z_K}.
\label{app:eqGDaRen}
\end{equation}
We denote this finite affine-shift coefficient by $a_{\rm aff}$. For a compressible fixed point
with $\overline K_R^*\neq0$, regularity requires $a_{\rm aff}$ to remain
finite.

At fixed bare couplings,
\begin{equation}
\ln a_{\rm aff}
=
-\ln D
-\ln\overline K_R
-\varepsilon\ln M
+\ln Z_\tau
-\ln Z_K.
\end{equation}
Taking an $M$ derivative gives
\begin{equation}
\left.
M\frac{d}{dM}
\ln a_{\rm aff}
\right|_0
=
-\varepsilon
-
\frac{\beta_K}{\overline K_R}
+
\left.
M\frac{d\ln Z_\tau}{dM}
\right|_0
-
\left.
M\frac{d\ln Z_K}{dM}
\right|_0.
\label{app:eqGDaDerivative1}
\end{equation}
Using
\begin{equation}
\left.
M\frac{d\ln Z_\tau}{dM}
\right|_0
=
\gamma-\gamma_\tau
\label{app:eqGDZtauDerivative}
\end{equation}
and reorganizing the remaining terms gives
\begin{equation}
\boxed{
\gamma+\gamma_\tau-\varepsilon
=
-\beta_\mu
\partial_{\overline\mu_R}\ln a_{\rm aff}
-
\beta_K
\partial_{\overline K_R}\ln a_{\rm aff}
}.
\label{app:eqGDWardRG}
\end{equation}
At a fixed point,
$\beta_\mu^*=\beta_K^*=0$,
and, provided
$\overline K_R^*\neq0$,
\begin{equation}
\boxed{
\gamma_\tau^*
+
\gamma^*
=
\varepsilon
}.
\label{app:eqGDgammaRelation}
\end{equation}
This is most precisely viewed as an affine-shift renormalization
identity. The change of flat reference configuration is an exact
redundancy of the compressible elastic theory, and the coefficient of
that change of variables must remain finite after renormalization.
Accordingly, $\gamma_\tau$ is fixed at the fixed point by the affine-shift
renormalization identity, which supplies the extra relation needed to
eliminate $\gamma_\tau^*$ from the scaling laws. The rotational Ward
identity of Eq.~(\ref{app:eqGDforceWard}) plays a complementary role by
relating the macroscopic force to the $p^2$ coefficient of the flexural
two-point vertex. The restriction $\overline K_R^*\neq0$ is
essential because $a_{\rm aff}$ becomes singular on the
vanishing-compression-modulus boundary.

\subsection{Consequences and connection with the NPRG variables}

With
\begin{equation}
\varepsilon
=
4-D,
\qquad
\eta
=
\gamma^*,
\end{equation}
Eq.~(\ref{app:eqGDgammaRelation}) gives
\begin{equation}
2-\gamma_\tau^*
=
D-2+\eta.
\label{app:eqGDytauFinal}
\end{equation}
Consequently,
\begin{equation}
\zeta-1
\sim
\widehat\tau_R,
\label{app:eqGDmLinearTau}
\end{equation}
and
\begin{equation}
\boxed{
\xi
\sim
\widehat\tau_R^{
-\frac{1}{D-2+\eta}
}
}.
\label{app:eqGDXiFinal}
\end{equation}
The anomalous equation-of-state exponent is
\begin{equation}
\boxed{
\theta_{\rm aff}
=
\frac{2-\eta}
{D-2+\eta}
}.
\label{app:eqGDthetaFinal}
\end{equation}

These relations clarify the role of $\widehat\tau_R$. Its relation to
the macroscopic force $f$ is supplied by the rotational Ward identity,
which gives
\begin{equation}
f
\sim
\widehat\tau_R^{
\frac{2-\eta}
{D-2+\eta}
}.
\label{app:eqGDforceTauFinal}
\end{equation}
At the same time,
Eq.~(\ref{app:eqGDmLinearTau}) shows that $\widehat\tau_R$ scales
linearly with the homogeneous extension variable of this
parametrization. Near the perturbative reference state,
$\zeta^2-1=(\zeta-1)(\zeta+1)\simeq2(\zeta-1)$; more generally, after
restoring a nonunit spontaneous reference extension,
$\zeta^2-\rho_{\rm sp}=(\zeta-\zeta_{\rm sp})(\zeta+\zeta_{\rm sp})$.
The two strain variables therefore differ only by a finite
multiplicative factor near the flat reference state and define the
same strain-controlled critical exponent. The correlation-length
exponent extracted from Eq.~(\ref{app:eqGDXiFinal}) therefore
corresponds naturally to the strain-controlled exponent in the
notation of the main text,
\begin{equation}
\nu_e
=
\frac{1}{D-2+\eta}.
\label{app:eqGDNuE}
\end{equation}
Combining Eqs.~(\ref{app:eqGDforceTauFinal}) and
(\ref{app:eqGDmLinearTau}) gives the anomalous equation of state and
the mechanical conversion between strain-controlled and
stress-controlled scaling discussed in the main text.

\end{document}